\documentclass[journal=jctcce,manuscript=article]{achemso}

\usepackage{amsmath}
\usepackage{amssymb}
\usepackage{bm}
\usepackage{booktabs}

\usepackage{graphicx}
\usepackage{url}
\usepackage{tikz}
\usepackage{float}
\usepackage{pdfpages}

\allowdisplaybreaks[4]

\newcommand{\angstrom}{\text{\AA}}
\newcommand{\Eh}{E_{\mathrm{h}}}

\newcommand{\Fzt}{\tilde{F}^{z}}

\newcommand{\Kref}{K^{\mathrm{Ref}}}

\setkeys{acs}{maxauthors = 0}

\author{Yu Jing}
\author{Yue Yu}
\author{Tai Wang}
\author{Yunlong Xiao}
\affiliation{College of Chemistry and Molecular Engineering,
Peking University, Beijing 100871, The People's Republic of China}
\email{xiaoyl@pku.edu.cn}

\title{Analytic Gradients for Noncollinear Tensor TDA}

\setkeys{acs}{articletitle = true}

\begin{document}
\linespread{1.12}\selectfont

\begin{abstract}
Open-shell time-dependent density functional theory (TDDFT) is a widely used tool for studying the excited states and photochemistry of open-shell molecules, yet both its spin-conserving and spin-flip variants suffer from spin contamination. We recently proposed the noncollinear tensor Tamm--Dancoff approximation (NT-TDA), which is built on a tensor kernel and takes a different route from conventional spin adaptation: rather than adapting the excited states themselves, it imposes spin-consistency conditions directly on the TDA $\bm A$ matrix, so that its eigenstates are automatically spin-pure without explicit spin adaptation. 
Unlike conventional open-shell TDDFT approaches that employ spin-conserving and spin-flip kernels, the present work uses a single noncollinear tensor kernel combined with the Z-vector method to derive a unified set of analytic-gradient equations for an arbitrary reference spin $S$ and the target spins $S-1$, $S$, and $S+1$, as allowed by spin coupling. The formulation applies to arbitrary exchange--correlation functionals, including LDA, GGA, meta-GGA, and hybrid functionals, without depending on their specific forms. We first validate the implementation by comparing the analytic gradients with finite-difference numerical gradients. We then use the analytic gradients to optimize the ground- and excited-state geometries of several molecules, including states with substantial double-excitation character relative to the closed-shell ground state, as well as states of different spin in odd-electron systems. Next, we use the analytic gradients of NT-TDA to locate minimum-energy conical intersections (MECIs) between states of the same spin, and show that the potential energy surfaces near the crossing have the correct topology, indicating the potential of the method for nonadiabatic molecular dynamics simulations. Finally, we use the analytic gradients to locate minimum-energy crossing points (MECPs) between potential energy surfaces of different spin multiplicities, which should facilitate theoretical studies of intersystem crossing and its rates.
\end{abstract}

\section{Introduction}
\label{sec:introduction}

Open-shell TDDFT is a collective term for methods that take a spin-open-shell reference, usually the single determinant with the highest $S_z$, and compute target states as single excitations from it. The target states are often open-shell themselves, but they may also be closed-shell. Open-shell TDDFT has a wide range of applications. First, for systems with an odd number of electrons, a TDDFT calculation is necessarily based on an open-shell reference. Second, even for even-electron systems, if the frontier orbitals are degenerate or nearly degenerate, the ground state has multiradical character and a closed-shell reference may be unstable; an open-shell reference is then a more robust choice. Third, even when the ground state is essentially closed-shell, an open-shell reference may be chosen deliberately, as in TADF and INVEST systems, where it yields meaningful predictions of the $S_1$--$T_1$ gap.\cite{Zhao_2026,Zhao_2026_emitters} Finally, for problems involving changes in molecular geometry, an open-shell reference offers a more consistent description, especially when the frontier orbitals undergo an inversion along the path.\cite{Krylov_2001,Shao_2003,Minezawa_2009}

Although choosing an open-shell reference makes TDDFT applicable in a wider range of situations, it also brings problems that do not arise in closed-shell TDDFT, the most important of which is spin contamination. Spin contamination has several sources, and they are difficult to separate strictly. The most important one is that the space of single excitations built from a high-$S_z$ reference is spin-incomplete. One can of course include more determinants (usually double or higher excitations) to make it complete, but this raises a new question: how should the matrix elements among these added configurations, and between them and the original ones, be determined?\cite{Sears_2003,Li_2010_saos1} Beyond the incompleteness of the excitation space, two other factors also introduce spin contamination, but both are relatively easy to handle. The first is that a UKS reference may itself be spin contaminated; this can be avoided by using a ROKS reference, and Li and Liu found that the effect is relatively small for the systems they examined.\cite{Li_2016_doublet} The second is the collinear exchange--correlation kernel, which breaks spin symmetry, and the extent of the spin contamination it introduces depends on the system, the state, and the functional. For pure functionals the collinear spin-flip kernel vanishes identically, so in practice a functional with a high fraction of HF exchange is usually needed to mitigate this deficiency;\cite{Shao_2003} adopting a noncollinear kernel instead avoids the problem altogether.\cite{Wang_2004,Li_2023_multicollinear,Dier_2026_dissociation}

A considerable number of open-shell TDDFT variants have now appeared, differing in how they deal with spin contamination, and in this paper we group them roughly into four classes.

The first class of methods stays strictly within the framework of linear-response TDDFT: the excitation space and its matrix elements are taken entirely from the reference and the chosen functional, and no additional treatment of spin contamination is introduced. Casida formulated the response equations for spin-conserving ($\Delta S_z=0$) TDDFT.\cite{Casida_1995} Krylov and co-workers extended this to spin-flip ($|\Delta S_z|=1$) TDDFT, using a collinear kernel and functionals with substantial exact exchange.\cite{Shao_2003} Wang and Ziegler then derived the corresponding noncollinear spin-flip kernel,\cite{Wang_2004,Wang_2005} based on the noncollinear LDA functional constructed by K\"ubler and co-workers.\cite{Kubler_1988} Extending this construction directly from LDA to gradient-dependent functionals introduces numerical instabilities where the magnetization vanishes.\cite{Li_2016_quartet,Li_2023_multicollinear} Our recently proposed multicollinear approach takes a different route: it builds a complete noncollinear functional from scratch, can be applied to any collinear functional,\cite{Pu_2023_noncollinear} and yields a numerically stable noncollinear spin-flip kernel for use in spin-flip TDDFT.\cite{Li_2023_multicollinear}

The second class of methods constructs a basis of TDDFT target states with definite total spin and specifies the interactions within it through various schemes. Li and Liu derived spin-adapted random-phase approximation equations using tensor operators and equations of motion, and translated the resulting expressions into S-TDDFT.\cite{Li_2010_saos1,Li_2011_saos2}
Subsequent developments include X-TDDFT,\cite{Li_2011_saos3} proposed by Li and Liu for $\Delta S=0$ states, and XSF-TDA, proposed by Zhao and Li for $\Delta S=-1$ states.\cite{Zhao_2026} The ideas behind X-TDDFT and XSF-TDA are fairly close: both take the average energy given by TDDFT and add the splitting given by tensor CIS, with the former mainly using matrix elements from the $\Delta S_z=0$ channel and the latter mainly using matrix elements from the $\Delta S_z=-1$ channel together with a scaling factor.\cite{Wang_2020_grad,Zhao_2026} Chibueze and Visscher showed that the $\Delta S=-1$ branch of S-TDDFT can produce spuriously low roots with pure functionals, which motivated them to propose quasi-spin-adapted SF-TDA (Q-SF-TDA), restricting full spin adaptation to substitutions among singly occupied orbitals.\cite{Chibueze_2025}
Zhang and Herbert's SA-SF-DFT also addresses $\Delta S = -1$ excitations and is closely related in spirit to S-TDDFT.\cite{Zhang_2015_sasf} Recent benchmark calculations have demonstrated its considerable accuracy.
\cite{Ojha_2026_benchmark} In these constructions, spin adaptation is applied directly to the single-excitation basis used in the TDDFT calculation.

The third class of methods no longer modifies the excitation space or the matrix elements, but modifies the reference instead. The single-excitation space of a single spin-flip reference is missing some configurations, and mixed-reference spin-flip TDDFT (MRSF-TDDFT) uses an equal-weight ensemble of the $S_z=+1$ and $-1$ components of a triplet as the reference, thereby recovering these configurations.\cite{Lee_2018_mrsf} However, the original construction uses a reference with $S=1$, and excitations from doubly occupied to virtual orbitals can still retain some spin contamination; CV-MRSF addresses this residual spin contamination by completing the core--virtual block.\cite{Lashkaripour_2026_cv} In addition, MRSF has also been formulated with a noncollinear kernel.\cite{Mazaherifar_2026_nc} MRSF has already found considerable application in photochemistry.\cite{Lee_2019_cibench} This is partly because it is functionally complete, offering analytic gradients,\cite{Lee_2019_mrsfgrad} spin--orbit couplings,\cite{Komarov_2023_soc} and nonadiabatic couplings,\cite{Lashkaripour_2026_nac} and partly because it is supported by a growing number of programs, such as Q-Chem,\cite{Chakraborty_2026_mrsf} GAMESS,\cite{Komarov_2023_gamess} and OpenQP.\cite{Mironov_2024_openqp}

\begin{figure}[htbp]
\centering
\begin{tikzpicture}[x=1cm,y=1cm,>=stealth,font=\small]
  \foreach \x/\y in {0/0,4/1.05,4/-1.05}{
    \begin{scope}[shift={(\x,\y)}]
      \draw[rounded corners=4pt] (-0.77,-0.62) rectangle (0.77,0.62);
      \foreach \level/\orb in {0.28/2s,-0.28/1s}{
        \node at (-0.48,\level) {$\orb$};
        \draw[line width=0.9pt] (-0.16,\level) -- (0.53,\level);
      }
    \end{scope}
  }
  \draw[->,red!75!black,line width=1.1pt] (0.18,-0.49) -- (0.18,-0.06);
  \draw[->,red!75!black,line width=1.1pt] (4.18,1.12) -- (4.18,1.55);
  \draw[->,green!45!black,line width=1.1pt] (4.18,-0.55) -- (4.18,-0.98);
  \node[below] at (0,-0.66) {$\lvert 1s{\uparrow}\rangle$};
  \draw[->] (0.91,0) -- (3.08,1.05);
  \draw[->] (0.91,0) -- (3.08,-1.05);
  \node[right] at (4.98,1.05) {$\lvert 2s{\uparrow}\rangle,\quad S_z=+\tfrac12$};
  \node[right] at (4.98,-1.05) {$\lvert 2s{\downarrow}\rangle,\quad S_z=-\tfrac12$};
\end{tikzpicture}
\caption{Orbital occupations for the two $1s\to 2s$ excitations of atomic hydrogen from the $1s{\uparrow}$ reference. Up and down arrows denote spin-up and spin-down electrons, respectively. The upper and lower branches correspond to $a^\dagger_{2s{\uparrow}}a_{1s{\uparrow}}$ and $a^\dagger_{2s{\downarrow}}a_{1s{\uparrow}}$, respectively. The two final configurations are projections of the same $S=1/2$ doublet, so spin consistency requires $\omega_{1s{\uparrow}\to 2s{\uparrow}}=\omega_{1s{\uparrow}\to 2s{\downarrow}}$.}
\label{fig:h-doublet}
\end{figure}
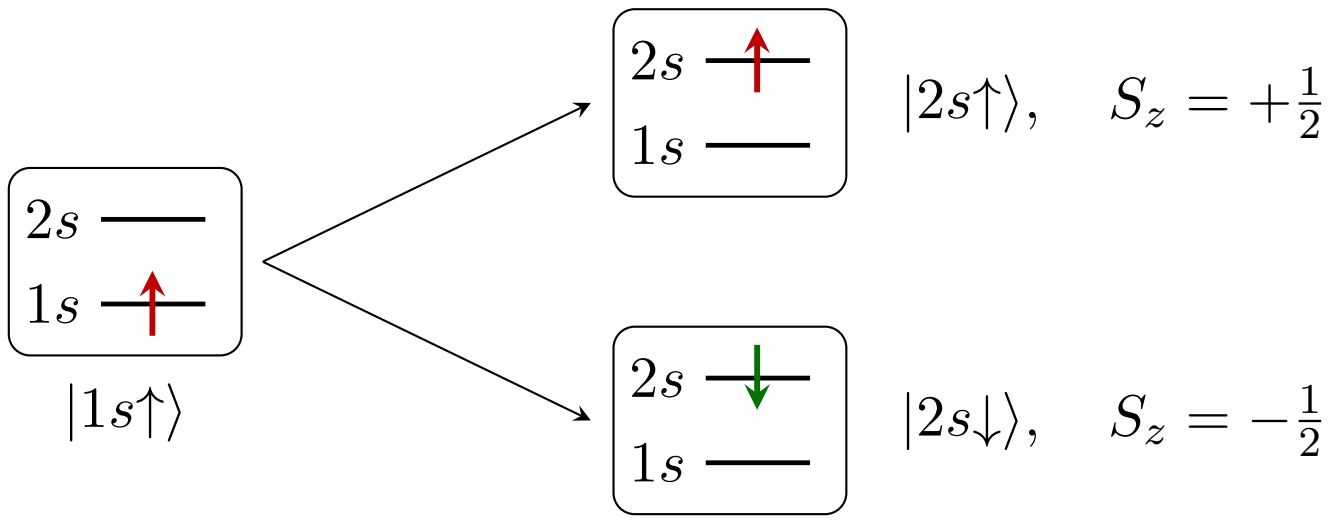

The fourth class of methods takes spin consistency as its starting point, as exemplified by our recently proposed noncollinear tensor Tamm--Dancoff approximation (NT-TDA).\cite{Qin_2026_nttda} Spin consistency is a requirement on the $\bm A$ matrix of TDA, or equivalently on the effective operator of TDA, and differs from the requirement that spin-adapted methods place on the solutions themselves. Specifically, different spin projections of the same multiplet must yield equivalent expressions for the excitation energy. Spin consistency implies spin adaptation, but the converse does not hold in general.\cite{Qin_2026_nttda} To illustrate this, we take the hydrogen atom as an example (Figure~\ref{fig:h-doublet}). Starting from $1s{\uparrow}$, excitation to either $2s{\uparrow}$ or $2s{\downarrow}$ necessarily gives a doublet. Both target states are spin pure, so no further spin adaptation is needed for this system: the target states are already spin eigenstates. Yet even with a noncollinear kernel, conventional TDA can assign different excitation energies to these two projections of the same doublet, and therefore does not satisfy the spin-consistency condition. NT-TDA restores the equivalence of these two projections through a parameter-free reconstruction in which a single spatial kernel $\Kref$ determines all 16 spin blocks. The resulting spin-tensor kernel describes all allowed target spins $S_t=S+\Delta S$, with $\Delta S=-1,0,+1$, within a single framework.

Analytic gradients connect TDDFT excitation energies to molecular structure.\cite{Furche_2002} With them, we can optimize excited-state geometries, obtain adiabatic excitation energies, locate conical intersections and spin crossings,\cite{Lee_2019_mrsfgrad,Bearpark_1994,Levine_2008,Zhang_2025_crossings} and propagate nonadiabatic trajectories.\cite{Wang_2021_nactddft} For open-shell systems, excited-state potential energy surfaces often lie close to one another or even cross, which makes these applications depend even more on analytic gradients. The standard approach combines the Lagrangian method with a Z-vector, so that a single Z-vector solution yields the gradient for all nuclear coordinates.\cite{Furche_2002} For spin-conserving and spin-flip TDDFT and their spin-adapted versions, the analytic gradients, like their parent energy methods, have been developed separately in different works, according to $\Delta S_z$ or the target spin.\cite{Furche_2002,Seth_2011,Wang_2020_grad,Li_2025_sfgrad}

The simple and unified framework of NT-TDA likewise makes the derivation and implementation of its gradients correspondingly simple. First, it does not single out the spin of the reference state and applies to any $S$, including half-integer values. Second, it treats the target states with $\Delta S=-1,0,+1$ with a single set of formulas, differing only in coefficients determined by spin symmetry. Third, the state that the reference is meant to describe is solved for together with the other excited states in the TDA matrix and is not treated differently. Finally, its formulation is independent of the functional, so the derivation and implementation of the gradients apply to all functionals, from LDA and GGA to meta-GGA, hybrid, and range-separated hybrid functionals.\cite{Qin_2026_nttda} This work presents such a unified gradient.

The paper is organized as follows. Section~\ref{sec:theory} combines the spin-tensor kernel of NT-TDA with the conventional Z-vector method to obtain the theoretical expressions for the gradients. Section~\ref{sec:results} first compares the analytic gradients with finite differences, and then examines their application to geometry optimization, to locating minimum-energy conical intersections (including their local topology), and to locating minimum-energy crossing points between states of different spin. Section~\ref{sec:conclusions} presents our conclusions.

\section{Theory}
\label{sec:theory}

Throughout this work, we use real one-component spatial molecular orbitals (MOs). The indices $i,j,k,l$ denote doubly occupied (closed) orbitals, $m,n,u,v$ singly occupied (open) orbitals, $a,b,c,d$ virtual orbitals, and $p,q,r,s$ (with primes as needed) general orbitals. The indices $\mu,\nu,\lambda,\eta,\kappa,\zeta$ label real one-component scalar atomic orbital (AO) basis functions. We use $\uparrow$ and $\downarrow$ for the two spin components and $\sigma,\tau$ for general spin indices. We use $\xi$ to denote a parameter specifying the molecular geometry, such as a Cartesian coordinate of a nucleus.

\subsection{Review of the NT-TDA method}
We developed NT-TDA\cite{Qin_2026_nttda} by imposing spin-consistency
conditions on the excitation matrix. Starting from a high-spin restricted
open-shell reference of spin $S$, the method treats target states of spin
$S_t=S+\Delta S$ in the three sectors $\Delta S=-1,0,+1$ allowed by spin
coupling. Because the gradients follow directly from how the excitation
matrices are built, we first review their construction.

The construction begins from the Tamm--Dancoff approximation to the
spin-adapted open-shell TDDFT (S-TDDFT) of Li and Liu.\cite{Li_2010_saos1}
Before spin consistency is imposed, the excitation matrix of each spin
sector is built from the two-component Fock matrix $\bm F^{\rm 2c}$ and
kernel $K^{\rm 2c}$,
\begin{equation}
 \bm A^{\Delta S}=\bm A^{\Delta S}\!\left(\bm F^{\rm 2c},K^{\rm 2c}\right).
 \label{eq:unreconstructed_inputs}
\end{equation}
For a collinear reference, the only nonzero spin blocks of \(\bm F^{2c}\) are $\bm F^{\uparrow\uparrow}$ and \(\bm F^{\downarrow\downarrow}\), which can equivalently be expressed as:
\begin{equation}
	\bm F^0=\tfrac12(\bm F^{\uparrow\uparrow}+\bm F^{\downarrow\downarrow}),\qquad
	\bm F^z=\tfrac12(\bm F^{\uparrow\uparrow}-\bm F^{\downarrow\downarrow}).
	\label{eq:spin_average_splitting}
\end{equation}
For a restricted open-shell reference, the zero-excitation-energy theorem (ZEET) expresses $\bm F^z$ in terms of the contraction of the spin-flip kernel with the spin density matrix.\cite{Wang_2025_zeroee,Qin_2026_nttda} Eliminating $\bm F^z$ from Eq.~\eqref{eq:unreconstructed_inputs} thus gives
\begin{equation}
 \bm A^{\Delta S}=\bm A^{\Delta S}\!\left(\bm F^0,K^{\rm 2c}\right).
 \label{eq:zeet_before_reconstruction}
\end{equation}

Spin consistency requires  the excitation matrix should be independent of the choice of \(S_z\). This condition is generally not satisfied by Eq. (\ref{eq:zeet_before_reconstruction}), except when exact Hartree--Fock exchange is used, for which the formulation reduces to tensor CIS. 
In our previous work,\cite{Qin_2026_nttda} a parameter-free reconstruction scheme was proposed to enforce spin consistency in Eq. (\ref{eq:zeet_before_reconstruction}), irrespective of the exchange--correlation functional or the reference spin. The reconstruction proceeds in two steps.
 First, the spin density matrix \(D^z=D^{\uparrow\uparrow}-D^{\downarrow\downarrow}\) is set to zero while keeping the total density matrix  \(D^0=D^{\uparrow\uparrow}+D^{\downarrow\downarrow}\) fixed. Second, the two-component kernel \(K^{2c}\) is reconstructed entirely from a single one-component kernel $\Kref(\bm D^0)=K^{\uparrow\downarrow,\uparrow\downarrow}(\bm D^0,\bm D^z=\bm 0)$.
\begin{equation}
 K^{\rm 2c}\;\longleftarrow\;
 \begin{pmatrix}
 (1-\hat P)\Kref & 0 & 0 & -\hat P\Kref \\
 0 & \Kref & 0 & 0 \\
 0 & 0 & \Kref & 0 \\
 -\hat P\Kref & 0 & 0 & (1-\hat P)\Kref
 \end{pmatrix},
 \label{eq:reconstructed_inputs}
\end{equation}
where the permutation operator $\hat P$ is defined by $(\hat P\Kref)_{pq,rs}=\Kref_{pr,qs}$.
With this kernel reconstruction, Eq. (\ref{eq:zeet_before_reconstruction}) becomes
\begin{equation}
	\bm A^{\Delta S}=\bm A^{\Delta S}\!\left(\bm F^0,\Kref\right).
	\label{eq:zeet_ref}
\end{equation}

To obtain an explicit expression for \(\bm A\) in Eq. (\ref{eq:zeet_ref}), we consider the simplest case, \(\Delta S=+1\).
This sector contains only closed-to-virtual (CV) excitations, and its matrix elements are
\begin{equation}
 A^{+1}_{(\mathrm{CV},ai),(\mathrm{CV},bj)}
 =\delta_{ij}(F^0_{ab}+\Fzt_{ab})
  -\delta_{ab}(F^0_{ji}-\Fzt_{ji})+\Kref_{ai,bj},
 \label{eq:plus_one}
\end{equation}
where
\begin{equation}
 \Fzt_{pq}=\tfrac12\sum_{u\in\mathrm{Open} }\Kref_{pq,uu}
 \label{eq:reconstructed_splitting}
\end{equation}
The spin splitting $\Fzt$ is obtained from the reconstructed kernel according to the ZEET.
 Substitution of Eq.~\eqref{eq:reconstructed_splitting} into Eq.~\eqref{eq:plus_one} shows that each matrix element is a linear combination of elements of $\bm F^0$ and $\Kref$.
The other two sectors, $\Delta S=-1, 0$, have more complex block structures and spin-coupling coefficients, but their matrix elements can still be expressed in the same linear form
\begin{equation}
	A_{MN}^{\Delta S}
	=\sum_{pq}c_{MN}^{\Delta S,pq}\,F^0_{pq}
	+\sum_{pqrs}d_{MN}^{\Delta S,pqrs}\,\Kref_{pq,rs},
	\label{eq:linear_nttda_matrix}
\end{equation}
where $M$ and $N$ label the spin-adapted configurations.
The determination of these coefficients, which are independent of the exchange-correlation functional and the system under study, is discussed in Appendix~\ref{app:tables}. Since these coefficients are constants with respect to nuclear coordinates, they do not contribute to the nuclear derivatives, which simplifies the subsequent gradient derivation.

\subsection{The NT-TDA Equations and Their Lagrangian Formulation}
\label{sec:lagrangian}
For a given spin sector, the excitation energy $\omega_I$ and normalized amplitude vector $\bm X$ of state $I$ satisfy the NT-TDA eigenvalue equation
\begin{equation}
\bm A\bm X=\omega_I\bm X,\qquad \bm X^{\rm T}\bm X=1.
\label{eq:total_energy}
\end{equation}
Here $\bm X$ stands for $\bm X^{(I)}$, the amplitude vector of state $I$, and we do not write the label $(I)$ explicitly below. Its component for configuration $M$ is denoted by $X_M$. We also omit the superscript $\Delta S$ from $\bm A^{\Delta S}$. The total energy of state $I$ is
\begin{equation}
 E_I=E^{\mathrm{ROREF}}+\omega_I=E^{\mathrm{ROREF}}+\bm X^{\rm T}\bm A\bm X,
\label{eq:state_energy}
\end{equation}
where $E^{\mathrm{ROREF}}$ is the energy of the high-spin restricted open-shell reference.

The reconstruction in NT-TDA prescribes evaluating only $\Kref$ at $\bm D^z=\bm 0$. Ref.~\citenum{Qin_2026_nttda} noted in its outlook that the same treatment could also be applied to $\bm F^0$, but considered this beyond its scope. Here we implement this extension: $\bm F^0$ is likewise evaluated at $\bm D^z=\bm 0$, and we apply this not only to the $\bm F^0$ in the excitation matrix but also to the SCF itself. We do so for two reasons.

First, it is theoretically more consistent: the SCF and NT-TDA use the same $\bm F^0$, which determines the orbitals and also enters the excitation matrix.

Second, it is numerically more robust. For systems in which $\rho^{\downarrow}$ vanishes or is very small, some collinear functionals become unstable, and the spin-down Fock matrix elements obtained in the SCF can be severely distorted. For the hydrogen atom at the PBE/cc-pVTZ level, the expectation value of $\bm F^{\downarrow\downarrow}$ on the occupied $1s$ orbital is as large as $28.88$~a.u. in both ROKS and UKS calculations; even when the spin-down Fock matrix is diagonalized directly in UKS, the lowest spin-down orbital energy is $+1.27$~a.u. Similar problems in the spin-down orbitals also occur for dissociating systems containing H atoms. Such distortions further affect the subsequent NT-TDA calculation. We therefore always evaluate $\bm F^0$ at $\bm D^z=\bm 0$, which is equivalent to optimizing a single set of spatial orbitals by finding the stationary point of the functional
\begin{equation}
 E^{\mathrm{SAO}}(\bm D^0)=E^{\mathrm{ROREF}}(\bm D^0,\bm D^z=\bm 0).
\label{eq:sao_objective}
\end{equation}
We refer to this orbital optimization scheme as spin-averaged-occupation SCF (SAOSCF). For a given set of orbitals, the occupations are averaged over the two spin components, as in Ref.~\citenum{Laqua_2018_spin_average}, leaving the total density matrix $\bm D^0$ unchanged and setting $\bm D^z$ to zero. Once the orbitals are obtained, we still fill the electrons according to the high-spin ROKS occupations and evaluate the energy of the high-spin reference with $E^{\mathrm{ROREF}}(\bm D^0,\bm D^z)$. A more detailed discussion of SAOSCF is given in Appendix~\ref{app:aoc}.

We now return to the expression for $E_I$ in Eq.~\eqref{eq:state_energy} and consider its derivative with respect to a nuclear coordinate $\xi$. The energy $E_I$ depends on $\xi$ explicitly, and implicitly through the orbital coefficients $C_{\mu p}$ and the amplitude vector $\bm X$. The chain rule gives
\begin{equation}
 \frac{dE_I}{d\xi}=\frac{\partial E_I}{\partial\xi}
 +\sum_{\mu p}\frac{\partial E_I}{\partial C_{\mu p}}\frac{dC_{\mu p}}{d\xi}
 +\left(\frac{\partial E_I}{\partial\bm X}\right)^{\rm T}\frac{d\bm X}{d\xi}.
\label{eq:energy_chain_rule}
\end{equation}
The last term in Eq.~\eqref{eq:energy_chain_rule} vanishes, because $E_I$ is stationary with respect to $\bm X$ under the normalization constraint. The second term does not, however: it requires $dC_{\mu p}/d\xi$, which means solving the coupled-perturbed Kohn--Sham (CPKS) equations for every nuclear coordinate. To avoid this, we introduce the Lagrangian\cite{Furche_2002,Wang_2020_grad}
\begin{equation}
 L=E^{\mathrm{ROREF}}+G-\Omega(\bm X^{\rm T}\bm X-1)+L_Z+L_W,
 \label{eq:lagrangian}
\end{equation}
where
\begin{align}
 G&=\sum_{MN}X_M A_{MN}X_N,\label{eq:excitation_G}\\
 L_Z&=\sum_{f_p\ne f_q}Z_{pq}F^0_{pq},\label{eq:constraint_z}\\
 L_W&=-\sum_{pq}W_{pq}(S_{pq}-\delta_{pq}).\label{eq:constraint_w}
\end{align}
The Lagrange multipliers $\Omega$, $\bm Z$, and $\bm W$ enforce amplitude normalization, SAOSCF orbital stationarity, and orbital orthonormality, respectively. Here $f_p$ is the total occupation of orbital $p$, and $S_{pq}$ is the overlap between molecular orbitals $p$ and $q$.

Rotations among equally occupied orbitals leave the total density matrix unchanged. The sum in Eq.~\eqref{eq:constraint_z} therefore runs only over pairs with $f_p\ne f_q$. Since $F^0_{pq}=F^0_{qp}$, only the sum $Z_{pq}+Z_{qp}$ enters the Lagrangian, and we may choose $Z_{pq}=Z_{qp}$.\cite{Li_2025_sfgrad} The sum in Eq.~\eqref{eq:constraint_w} runs over all orbital pairs, including $p=q$. The symmetry of the overlap matrix allows us to choose $W_{pq}=W_{qp}$. The stationarity conditions for the Lagrangian are
\begin{align}
\frac{\partial L}{\partial\Omega}=0&\quad\Longrightarrow\quad \bm X^{\rm T}\bm X=1,\label{eq:stat_norm}\\
\frac{\partial L}{\partial\bm X}=\bm 0&\quad\Longrightarrow\quad \bm A\bm X=\Omega\bm X,\label{eq:stat_eigen}\\
\frac{\partial L}{\partial Z_{pq}}=0&\quad\Longrightarrow\quad F^0_{pq}=0,\quad f_p\ne f_q,\label{eq:stat_scf}\\
\frac{\partial L}{\partial W_{pq}}=0&\quad\Longrightarrow\quad S_{pq}=\delta_{pq},\label{eq:stat_metric}\\
\frac{\partial L}{\partial C_{\mu p}}=0&\quad\Longrightarrow\quad\frac{\partial E^{\mathrm{ROREF}}}{\partial C_{\mu p}}+\frac{\partial G}{\partial C_{\mu p}}+\frac{\partial L_Z}{\partial C_{\mu p}}+\frac{\partial L_W}{\partial C_{\mu p}}=0.\label{eq:stat_coeff}
\end{align}
Equations~\eqref{eq:stat_norm} and~\eqref{eq:stat_eigen} reproduce the normalization condition and the NT-TDA eigenvalue equation. Equations~\eqref{eq:stat_scf} and~\eqref{eq:stat_metric} express SAOSCF orbital stationarity and orbital orthonormality. The converged SAOSCF and NT-TDA solutions thus satisfy Eqs.~\eqref{eq:stat_norm}--\eqref{eq:stat_metric}, with $\Omega=\omega_I$ and $L=E_I$. Equation~\eqref{eq:stat_coeff} determines the remaining multipliers $\bm Z$ and $\bm W$.

Multiplying Eq.~\eqref{eq:stat_coeff} by $C_{\mu q}/2$, summing over $\mu$, and using orbital orthonormality and the symmetry of $\bm W$, we obtain
\begin{equation}
 Y_{qp}+Q_{qp}+\frac12\sum_\mu C_{\mu q}\frac{\partial L_Z}{\partial C_{\mu p}}=W_{qp},\label{eq:mo_multiplier}
\end{equation}
where
\begin{align}
 Y_{qp}&\equiv\frac12\sum_\mu C_{\mu q}\frac{\partial E^{\mathrm{ROREF}}}{\partial C_{\mu p}},\label{eq:y_definition}\\
 Q_{qp}&\equiv\frac12\sum_\mu C_{\mu q}\frac{\partial G}{\partial C_{\mu p}}.\label{eq:q_definition}
\end{align}
The explicit expressions for $Y_{qp}$ and $Q_{qp}$ are given in Appendix~\ref{app:orbital_response}, so the only term in Eq.~\eqref{eq:mo_multiplier} still to be evaluated is the derivative of $L_Z$ with respect to the orbital coefficients. Differentiating Eq.~\eqref{eq:constraint_z} and using $Z_{rs}=Z_{sr}$ and the permutation symmetry of the kernel gives
\begin{equation}
 \frac12\sum_\mu C_{\mu q}\frac{\partial L_Z}{\partial C_{\mu p}}
 =\sum_{f_r\ne f_s}
 \left(\delta_{pr}F^0_{qs}+f_p K^{\mathrm{SAO}}_{qp,rs}\right)Z_{rs}.
 \label{eq:lz_projection}
\end{equation}
Here $K^{\mathrm{SAO}}_{qp,rs}$ is the MO matrix element of the kernel
\begin{equation}
 K^{\mathrm{SAO}}_{\mu\nu,\lambda\eta}
 \equiv\left.\frac{\partial F^0_{\mu\nu}}{\partial D^0_{\lambda\eta}}\right|_{D^z=0},
 \label{eq:charge_kernel}
\end{equation}
which is the response of $\bm F^0$ to the total density matrix at $\bm D^{\uparrow\uparrow}=\bm D^{\downarrow\downarrow}=\bm D^0/2$.

Subtracting the $pq$ component of Eq.~\eqref{eq:mo_multiplier} from its $qp$ component eliminates $W_{qp}=W_{pq}$ and gives
\begin{equation}
 \frac12\sum_\mu\left(
 C_{\mu q}\frac{\partial L_Z}{\partial C_{\mu p}}
 -C_{\mu p}\frac{\partial L_Z}{\partial C_{\mu q}}
 \right)
 =-(Y_{qp}-Y_{pq})-(Q_{qp}-Q_{pq}).
 \label{eq:z_vector_antisym}
\end{equation}
Using Eq.~\eqref{eq:lz_projection} and $K^{\mathrm{SAO}}_{pq,rs}=K^{\mathrm{SAO}}_{qp,sr}$ in Eq.~\eqref{eq:z_vector_antisym} gives the Z-vector equation for $f_p\ne f_q$,
\begin{equation}
 \sum_{f_r\ne f_s}
 \left[\delta_{pr}F^0_{qs}-\delta_{qr}F^0_{ps}
 +(f_p-f_q)K^{\mathrm{SAO}}_{qp,rs}\right]Z_{rs}
 =Y_{pq}-Y_{qp}+Q_{pq}-Q_{qp}.
 \label{eq:exc_adjoint}
\end{equation}
Once we have solved Eq.~\eqref{eq:exc_adjoint} for $\bm Z$, we obtain $\bm W$ from Eq.~\eqref{eq:mo_multiplier}.

\subsection{Analytic Nuclear Gradients}
\label{sec:analytic_gradients}
At the stationary point, $L=E_I$. As a nucleus moves along a Cartesian coordinate $\xi$, the orbitals, excitation amplitudes, and Lagrange multipliers generally change. Each of their derivatives in the chain rule multiplies a partial derivative of $L$ that vanishes by Eqs.~\eqref{eq:stat_norm}--\eqref{eq:stat_coeff}. Consequently,
\begin{equation}
 \frac{dE_I}{d\xi}=\frac{dL}{d\xi}=\frac{\partial L}{\partial\xi}.
 \label{eq:stationary_derivative}
\end{equation}
Substituting Eqs.~\eqref{eq:lagrangian}--\eqref{eq:constraint_w} gives
\begin{equation}
 \frac{dE_I}{d\xi}
 =\frac{\partial E^{\mathrm{ROREF}}}{\partial\xi}
 +\sum_{MN}X_M X_N\frac{\partial A_{MN}}{\partial\xi}
 +\sum_{f_p\ne f_q} Z_{pq}\frac{\partial F^0_{pq}}{\partial\xi}
 -\sum_{pq}W_{pq}\frac{\partial S_{pq}}{\partial\xi}.
 \label{eq:final_state_gradient}
\end{equation}
Substituting Eq.~\eqref{eq:linear_nttda_matrix} into Eq.~\eqref{eq:final_state_gradient}, we obtain
\begin{equation}
 \begin{aligned}
 \frac{dE_I}{d\xi}
 &=\frac{\partial E^{\mathrm{ROREF}}}{\partial\xi}
 +\sum_{MN}X_M X_N\left(
 \sum_{pq} c^{\Delta S,pq}_{MN}\frac{\partial F^0_{pq}}{\partial\xi}
 +\sum_{pqrs} d^{\Delta S,pqrs}_{MN}\frac{\partial\Kref_{pq,rs}}{\partial\xi}
 \right)\\
 &\quad +\sum_{f_p\ne f_q} Z_{pq}\frac{\partial F^0_{pq}}{\partial\xi}
 -\sum_{pq}W_{pq}\frac{\partial S_{pq}}{\partial\xi}.
 \end{aligned}
 \label{eq:matrix_derivative}
\end{equation}
The first term in Eq.~\eqref{eq:matrix_derivative}, corresponding to the derivative of the high-spin reference energy, is given in Appendix~\ref{app:reference_derivative}. The remaining terms involve the derivatives of three matrices, $\bm F^0$, $\Kref$, and $\bm S$, with respect to the nuclear coordinate $\xi$. These derivatives can be readily evaluated from the derivatives of the corresponding AO matrix elements given in Appendix~\ref{app:kernel_deriv},
\begin{align}
 \frac{\partial F^0_{pq}}{\partial\xi}
 &=\sum_{\mu\nu}C_{\mu p}C_{\nu q}\frac{\partial F^0_{\mu\nu}}{\partial\xi},
 \label{eq:fixed_fock}\\
 \frac{\partial\Kref_{pq,rs}}{\partial\xi}
 &=\sum_{\mu\nu\lambda\eta}C_{\mu p}C_{\nu q}C_{\lambda r}C_{\eta s}
 \frac{\partial\Kref_{\mu\nu,\lambda\eta}}{\partial\xi},
 \label{eq:fixed_kernel}\\
 \frac{\partial S_{pq}}{\partial\xi}
 &=\sum_{\mu\nu}C_{\mu p}C_{\nu q}\frac{\partial S_{\mu\nu}}{\partial\xi}.
 \label{eq:overlap_derivative}
\end{align}
This expression applies to all three spin sectors.

\section{Computational Results and Discussion}
\label{sec:results}

\subsection{Benchmark against Finite-Difference Gradients}
\label{sec:validation}
The analytic gradients were implemented in \textsc{NEST}, which uses PySCF as its underlying electronic structure package.\cite{Sun_2018_pyscf,Sun_2020_pyscf} We tested all three spin sectors at an O--O distance of $R=2.000\,a_0$, using a triplet reference, the 6-31G basis set,\cite{Hehre_1972} and a level-5 quadrature grid. Four exchange--correlation functionals were selected: SVWN,\cite{Slater_1951,Vosko_1980} BLYP,\cite{Becke_1988,Lee_1988} B3LYP,\cite{Becke_1993,Stephens_1994} and TPSS,\cite{Tao_2003} representing local, gradient-dependent, hybrid, and meta-GGA functionals, respectively.

For each functional, we selected three electronic terms in each spin sector. The selected terms are listed in Table~\ref{tab:oxygen} in ascending energy order. For each term $I$, we calculated the numerical gradient using central finite differences. Specifically, the two nuclei were displaced in opposite directions by $h/2$ along the bond, keeping the molecular midpoint fixed. The reference orbitals and NT-TDA excitation energies were recomputed at both displaced geometries using the original quadrature grid. The numerical derivative was calculated as
\[
 \frac{dE_I}{dR}\approx\frac{E_I(R+h)-E_I(R-h)}{2h},
 \qquad E_I=E^{\mathrm{ROREF}}+\omega_I,
\]
with $h=5\times10^{-4}\,a_0$. For degenerate terms, we compared the mean analytic gradient with the finite-difference derivative of the mean energy of the two components.

\begin{table}[p]
\centering
\caption{NT-TDA energies $\omega_I=E_I-E^{\mathrm{ROREF}}$ (eV) and analytic and central finite-difference (FD) derivatives $dE_I/dR$ ($\Eh/a_0$) of $\mathrm{O_2}$ at $R=2.000\,a_0$. Energies are relative to the high-spin reference. For degenerate terms, the values are averages over both components. Differences are analytic minus FD, evaluated before rounding.}
\label{tab:oxygen}
\footnotesize\setlength{\tabcolsep}{5pt}
\renewcommand{\arraystretch}{0.89}
\begin{tabular}{llrrrr}
\toprule
Term & Functional & $\omega_I$ (eV) & Analytic & FD & Difference \\
\midrule\multicolumn{6}{l}{Singlet ($\Delta S=-1$)} \\
${}^{1}\Delta_g$ & SVWN & 0.9748 & -0.4899461 & -0.4899464 & $3.49\times10^{-7}$ \\
 & BLYP & 0.7455 & -0.5295093 & -0.5295097 & $3.47\times10^{-7}$ \\
 & B3LYP & 0.7607 & -0.4948282 & -0.4948286 & $3.50\times10^{-7}$ \\
 & TPSS & 0.6485 & -0.5214643 & -0.5214647 & $3.52\times10^{-7}$ \\
\addlinespace[2pt]
${}^{1}\Sigma_g^+$ & SVWN & 1.9660 & -0.4891023 & -0.4891027 & $3.49\times10^{-7}$ \\
 & BLYP & 2.2019 & -0.5286570 & -0.5286574 & $3.46\times10^{-7}$ \\
 & B3LYP & 2.1445 & -0.4926372 & -0.4926376 & $3.49\times10^{-7}$ \\
 & TPSS & 2.5270 & -0.5179653 & -0.5179656 & $3.49\times10^{-7}$ \\
\addlinespace[2pt]
${}^{1}\Sigma_u^-$ & SVWN & 10.2847 & -0.9847331 & -0.9847335 & $3.84\times10^{-7}$ \\
 & BLYP & 9.8576 & -1.0172252 & -1.0172255 & $3.85\times10^{-7}$ \\
 & B3LYP & 9.3447 & -0.9947570 & -0.9947574 & $3.90\times10^{-7}$ \\
 & TPSS & 9.8694 & -1.0130766 & -1.0130770 & $3.85\times10^{-7}$ \\
\midrule\multicolumn{6}{l}{Triplet ($\Delta S=0$)} \\
${}^{3}\Sigma_g^-$ & SVWN & -0.0649 & -0.4914679 & -0.4914683 & $3.49\times10^{-7}$ \\
 & BLYP & -0.0817 & -0.5280842 & -0.5280845 & $3.48\times10^{-7}$ \\
 & B3LYP & -0.1618 & -0.4939746 & -0.4939749 & $3.51\times10^{-7}$ \\
 & TPSS & -0.0967 & -0.5154353 & -0.5154356 & $3.42\times10^{-7}$ \\
\addlinespace[2pt]
${}^{3}\Pi_g$ & SVWN & 9.1195 & -0.7629038 & -0.7629042 & $3.76\times10^{-7}$ \\
 & BLYP & 9.0372 & -0.8071120 & -0.8071124 & $3.74\times10^{-7}$ \\
 & B3LYP & 9.1226 & -0.7984973 & -0.7984977 & $3.75\times10^{-7}$ \\
 & TPSS & 9.1756 & -0.8038230 & -0.8038234 & $3.75\times10^{-7}$ \\
\addlinespace[2pt]
${}^{3}\Delta_u$ & SVWN & 10.3617 & -0.9852920 & -0.9852923 & $3.88\times10^{-7}$ \\
 & BLYP & 9.9547 & -1.0198942 & -1.0198946 & $3.87\times10^{-7}$ \\
 & B3LYP & 9.5012 & -0.9993258 & -0.9993262 & $3.92\times10^{-7}$ \\
 & TPSS & 9.9355 & -1.0152221 & -1.0152225 & $3.87\times10^{-7}$ \\
\midrule\multicolumn{6}{l}{Quintet ($\Delta S=+1$)} \\
${}^{5}\Sigma_u^-$ & SVWN & 21.1090 & -1.3835811 & -1.3835809 & $-2.01\times10^{-7}$ \\
 & BLYP & 20.9589 & -1.4108922 & -1.4108920 & $-1.95\times10^{-7}$ \\
 & B3LYP & 21.3135 & -1.4309953 & -1.4309951 & $-2.09\times10^{-7}$ \\
 & TPSS & 21.2318 & -1.4331019 & -1.4331017 & $-2.08\times10^{-7}$ \\
\addlinespace[2pt]
${}^{5}\Pi_g$ & SVWN & 22.5432 & -1.5820467 & -1.5820465 & $-1.27\times10^{-7}$ \\
 & BLYP & 22.1265 & -1.5997337 & -1.5997335 & $-1.13\times10^{-7}$ \\
 & B3LYP & 21.9830 & -1.6217871 & -1.6217869 & $-1.01\times10^{-7}$ \\
 & TPSS & 22.3770 & -1.6093715 & -1.6093713 & $-1.16\times10^{-7}$ \\
\addlinespace[2pt]
${}^{5}\Sigma_g^-$ & SVWN & 25.7572 & -1.1348281 & -1.1348279 & $-1.90\times10^{-7}$ \\
 & BLYP & 25.8194 & -1.1486631 & -1.1486630 & $-1.76\times10^{-7}$ \\
 & B3LYP & 26.4886 & -1.1384492 & -1.1384490 & $-2.32\times10^{-7}$ \\
 & TPSS & 26.4907 & -1.1513820 & -1.1513818 & $-1.72\times10^{-7}$ \\
\bottomrule
\end{tabular}
\end{table}

Table~\ref{tab:oxygen} shows close agreement between the analytic and numerical gradients, with differences on the order of $10^{-7}$~a.u. To further validate the implementation, we also compared the analytic and numerical gradients for two odd-electron systems. The detailed results are provided in Section~S1 of the Supporting Information, where the differences are also found to be on the order of $10^{-7}$--$10^{-8}$~a.u.

\subsection{Geometry Optimization of Target States in the $\Delta S = -1$, $0$, and $+1$ Sectors}
\label{sec:geometry}

\subsubsection{$\Delta S = -1$: Singlet States from a Triplet Reference}
The dark state \(2\,{}^1A_g\) of \(s\)-trans-1,3-butadiene exhibits pronounced double-excitation character. Compared with the ground state \(1\,{}^1A_g\), this excited state also shows a pronounced reversal of the carbon--carbon bond-length alternation (BLA).\cite{Mazur_2011,Park_2021} Specifically, in the ground state, the terminal C--C bonds (1--2 and 3--4) have greater double-bond character, whereas in the excited state, the double-bond character shifts toward the central C--C bond (2--3). The BLA, defined as the length of the central C--C bond minus the average length of the two terminal C--C bonds, provides a quantitative measure of this reversal: the BLA changes from positive to negative.

\begin{table}[htbp]\centering\small\setlength{\tabcolsep}{4pt}
\caption{Optimized C--C bond lengths and bond-length alternation (BLA, \angstrom) of $s$-trans-butadiene, where BLA is the central bond length minus the mean terminal bond length. NT-TDA calculations used 6-311G**.\cite{Krishnan_1980} The Kohn--Sham (KS), TDA, and dressed-TDA (DTDA) results are from Table~IV of Mazur et al.\cite{Mazur_2011} and were obtained with PBE0/6-311++G**. CASPT2 values are from Refs.~\citenum{Page_2003,BoggioPasqua_2004}.}
\label{tab:butadiene}
\begin{tabular}{llrrrr}\toprule
Method & Functional & 1--2 & 2--3 & 3--4 & BLA \\ \midrule
\multicolumn{6}{c}{$1\,{}^1A_g$} \\
CASPT2 & --- & 1.348 & 1.454 & 1.348 & +0.106 \\
KS & PBE0 & 1.336 & 1.452 & 1.336 & +0.116 \\
NT-TDA & PBE0 & 1.342 & 1.445 & 1.342 & +0.103 \\
NT-TDA & B3LYP & 1.343 & 1.451 & 1.343 & +0.108 \\
\midrule
\multicolumn{6}{c}{$2\,{}^1A_g$} \\
CASPT2 & --- & 1.500 & 1.401 & 1.500 & -0.099 \\
TDA & PBE0 & 1.407 & 1.442 & 1.407 & +0.035 \\
DTDA & PBE0 & 1.456 & 1.412 & 1.456 & -0.044 \\
NT-TDA & PBE0 & 1.482 & 1.393 & 1.482 & -0.089 \\
NT-TDA & B3LYP & 1.487 & 1.397 & 1.487 & -0.090 \\
\bottomrule\end{tabular}\end{table}

We calculated the BLA values for both states, as reported in Table~\ref{tab:butadiene}, and compared them with high-level CASPT2 results.\cite{Page_2003,BoggioPasqua_2004} For this excited state with pronounced double-excitation character, conventional TDA with the PBE0 functional\cite{Perdew_1996,Adamo_1999} used in the previous study\cite{Mazur_2011} fails even to predict the correct sign of the BLA, and thus misses the reversal. DTDA yields the qualitatively correct result but substantially underestimates the magnitude of the reversal. In contrast, the BLA values obtained with NT-TDA are in much closer agreement with the CASPT2 results. To examine whether this result depends on the choice of functional, we also performed calculations with B3LYP, which yielded results very similar to those obtained with PBE0.

\subsubsection{$\Delta S = 0$: Doublet States from a Doublet Reference}
We optimized doublet states of $\mathrm{N_2^+}$ and $\mathrm{CH_2O^+}$ with B3LYP/aug-cc-pVTZ\cite{Dunning_1989,Kendall_1992} and a level-5 quadrature grid. Wang et al.\cite{Wang_2020_grad} constrained $\mathrm{CH_2O^+}$ to $C_{2v}$ symmetry in their U-TDDFT and X-TDDFT optimizations. We imposed the same constraint on all four states to compare the geometries and adiabatic excitation energies on the same footing. The optimized geometries, adiabatic excitation energies, and corresponding mean absolute errors are summarized in Table~\ref{tab:doublets}.

\begin{table}[htbp]\centering\small\setlength{\tabcolsep}{4pt}
\caption{Optimized doublet geometries (bond lengths $r_{\rm NN}$, $r_{\rm CO}$, and $r_{\rm CH}$ in \angstrom{} and the bond angle $\theta_{\rm HCH}$ in degrees) and adiabatic excitation energies $T_e$ (eV) of $\mathrm{N_2^+}$ and $\mathrm{CH_2O^+}$ ($C_{2v}$) at the B3LYP/aug-cc-pVTZ level. Reference ic-MRCISD+Q, U-TDDFT (UKS reference), and X-TDDFT (ROKS reference) values are from Ref.~\citenum{Wang_2020_grad}.}
\label{tab:doublets}
\begin{tabular}{llrrrr}\toprule
Quantity & State & ic-MRCISD+Q & U-TDDFT & X-TDDFT & NT-TDA \\ \midrule
\multicolumn{6}{l}{$\mathrm{N}_2^+$} \\
$r_{\mathrm{NN}}$ (\angstrom) & $1\,{}^2\Sigma_g^+$ & 1.124 & 1.105 & 1.104 & 1.105 \\
 & $2\,{}^2\Sigma_u^+$ & 1.266 & 1.205 & 1.262 & 1.256 \\
$T_e$ (eV) & $2\,{}^2\Sigma_u^+$ & 7.94 & 5.45 & 6.64 & 7.06 \\
\midrule\multicolumn{6}{l}{$\mathrm{CH}_2\mathrm{O}^+$} \\
$r_{\mathrm{CO}}$ (\angstrom) & $1\,{}^2B_1$ & 1.203 & 1.188 & 1.188 & 1.186 \\
 & $1\,{}^2B_2$ & 1.352 & 1.338 & 1.338 & 1.343 \\
 & $1\,{}^2A_1$ & 1.299 & 1.275 & 1.276 & 1.275 \\
 & $2\,{}^2B_2$ & 1.231 & 1.204 & 1.198 & 1.208 \\
$r_{\mathrm{CH}}$ (\angstrom) & $1\,{}^2B_1$ & 1.113 & 1.119 & 1.118 & 1.120 \\
 & $1\,{}^2B_2$ & 1.095 & 1.099 & 1.099 & 1.096 \\
 & $1\,{}^2A_1$ & 1.103 & 1.110 & 1.110 & 1.108 \\
 & $2\,{}^2B_2$ & 1.155 & 1.162 & 1.171 & 1.158 \\
$\theta_{\rm HCH}$ (deg) & $1\,{}^2B_1$ & 121.2 & 119.5 & 119.8 & 119.3 \\
 & $1\,{}^2B_2$ & 123.5 & 122.7 & 122.8 & 123.4 \\
 & $1\,{}^2A_1$ & 135.4 & 133.1 & 133.2 & 132.9 \\
 & $2\,{}^2B_2$ & 85.8 & 81.9 & 83.2 & 87.3 \\
$T_e$ (eV) & $1\,{}^2B_2$ & 3.07 & 3.25 & 3.11 & 3.07 \\
 & $1\,{}^2A_1$ & 4.84 & 5.11 & 4.98 & 4.78 \\
 & $2\,{}^2B_2$ & 5.33 & 5.52 & 5.43 & 5.41 \\
\midrule
\multicolumn{6}{l}{Mean absolute errors relative to ic-MRCISD+Q} \\
\multicolumn{3}{l}{Bond lengths (10, \angstrom)} & 0.018 & 0.014 & 0.012 \\
\multicolumn{3}{l}{Bond angles (4, deg)} & 2.2 & 1.7 & 1.5 \\
\multicolumn{3}{l}{$T_e$ (4, eV)} & 0.78 & 0.40 & 0.26 \\
\bottomrule\end{tabular}\end{table}

Overall, the statistical results show that NT-TDA, while satisfying the spin-consistency condition, yields competitive accuracy in predicting bond lengths, bond angles, and excitation energies compared with spin-adapted X-TDDFT and conventional U-TDDFT.

\subsubsection{$\Delta S = +1$: Quartet States from a Doublet Reference}
We optimized the ground doublet $X\,{}^2\Sigma_g^+$ and the quartet $a\,{}^4\Sigma_u^+$ of $\mathrm{N_2^+}$ separately in the $\Delta S=0$ and $+1$ sectors, respectively. Both calculations used a doublet reference, the aug-cc-pVTZ basis, and level-5 quadrature. The adiabatic excitation energy $T_e=E_Q(r_Q)-E_D(r_D)$ excludes zero-point corrections.

\begin{table}[htbp]\centering\small
\caption{Equilibrium N--N distances for the doublet ($r_D$) and quartet ($r_Q$) and adiabatic excitation energies ($T_e$) of $\mathrm{N_2^+}$. The ic-MRCISD+Q/aug-cc-pCV5Z-DK values are from Table~1 of Qin et al.\cite{Qin_2021_n2plus} We converted their $T_e$ of $39\,380.57~\mathrm{cm}^{-1}$ to eV.}
\label{tab:quartet_geometry}
\setlength{\tabcolsep}{9pt}
\begin{tabular}{lrrr}\toprule
Method & $r_D$ (\angstrom) & $r_Q$ (\angstrom) & $T_e$ (eV) \\ \midrule
BLYP & 1.116 & 1.335 & 5.117 \\
PBE & 1.115 & 1.324 & 5.272 \\
TPSS & 1.114 & 1.329 & 5.139 \\
B3LYP & 1.105 & 1.316 & 5.037 \\
PBE0 & 1.104 & 1.306 & 5.073 \\
BH\&HLYP & 1.094 & 1.298 & 4.817 \\
CAM-B3LYP & 1.101 & 1.308 & 5.034 \\
\midrule
ic-MRCISD+Q & 1.1169 & 1.3498 & 4.883 \\
\bottomrule\end{tabular}\end{table}

Table~\ref{tab:quartet_geometry} summarizes the equilibrium bond lengths of the doublet and quartet states of $\mathrm{N_2^+}$, as well as the adiabatic excitation energy between them. The results obtained with the seven functionals are generally consistent with one another, without showing substantial functional dependence. Furthermore, comparison with the high-level ic-MRCISD+Q benchmarks confirms that the results obtained with all seven functionals are reasonable.

\subsection{Conical Intersections and Local Surface Topology}
\label{sec:meci}
We examined seven $S_0/S_1$ conical intersections in ethylene, methyliminium, the protonated Schiff base PSB3, and styrene,\cite{Nikiforov_2014,Lee_2019_cibench} as well as the planar and twisted intersections of fulvene.\cite{Paterson_2004,Sicilia_2007,Segarra_2026} In each case, the two lowest singlets were obtained in the $\Delta S=-1$ sector from a common triplet reference.

To locate minimum-energy conical intersections (MECIs), we minimized the penalty function of Levine et al.\cite{Levine_2008}
\begin{equation}
 F_\sigma(\bm R)=\frac{E_0(\bm R)+E_1(\bm R)}{2}
 +\sigma\frac{d(\bm R)^2}{d(\bm R)+\alpha},\qquad
 \alpha=0.02\,\Eh ,
 \label{eq:penalty}
\end{equation}
where $d=E_1-E_0$. At each penalty weight $\sigma$, we minimized $F_\sigma$ using the analytic gradients of both states. The largest absolute component of the penalty gradient along the allowed coordinates had to fall below $5\times10^{-4}\,\Eh/a_0$. If the gap remained above the prescribed tolerance, the optimization continued from the current geometry with a larger $\sigma$. Section~S2 of the Supporting Information gives the penalty weights and convergence tests for both sets of intersections.

\subsubsection{Locating Seven MECIs}
For the seven intersections in Table~\ref{tab:crossings}, we used BH\&HLYP,\cite{Becke_1993_half,Becke_1988,Lee_1988} B3LYP, and TPSS with the 6-31+G** basis set\cite{Hehre_1972,Hariharan_1973,Clark_1983} and a gap tolerance of $3.6\times10^{-4}\,\Eh$ (approximately 0.01~eV). The intersection energy $\Delta E_{\rm CI}=\tfrac12(E_0+E_1)_{\rm CI}-E_0(\bm R_{\rm FC})$ is measured relative to the NT-TDA ground-state energy at the Franck--Condon (FC) geometry. For each functional, we optimized the FC geometry on the NT-TDA $S_0$ surface using analytic gradients and a level-2 quadrature grid. For PSB3 we used the \textit{trans} isomer. The MRCISD energies are relative to the corresponding multireference ground-state minima.\cite{Nikiforov_2014}

\begin{table}[!htbp]\centering\footnotesize\setlength{\tabcolsep}{3pt}
\caption{Intersection energies relative to $S_0$ at the FC geometry and all-atom RMSDs from the MRCISD/6-31+G** structures.\cite{Nikiforov_2014} We removed translation and rotation with fixed atom correspondence. The MAE is the arithmetic mean of the seven nonnegative RMSDs.}
\label{tab:crossings}
\begin{tabular}{lrrrrrrr}\toprule
 & \multicolumn{4}{c}{$\Delta E_{\rm CI}$ (eV)} & \multicolumn{3}{c}{RMSD (\angstrom)} \\
\cmidrule(lr){2-5}\cmidrule(lr){6-8}
Structure & MRCISD & BH\&HLYP & B3LYP & TPSS & BH\&HLYP & B3LYP & TPSS \\ \midrule
Ethylene, twisted & 4.79 & 4.82 & 4.35 & 4.24 & 0.0131 & 0.2004 & 0.2046 \\
Ethylene, ethylidene & 4.69 & 4.34 & 4.32 & 4.22 & 0.0149 & 0.0196 & 0.0396 \\
Methyliminium, twisted & 3.82 & 3.68 & 3.98 & 3.91 & 0.0294 & 0.0942 & 0.0854 \\
Methyliminium, methylimine & 5.63 & 5.15 & 5.21 & 5.05 & 0.0181 & 0.0213 & 0.0339 \\
PSB3, twisted & 2.38 & 2.34 & 2.93 & 3.04 & 0.0066 & 0.2531 & 0.2647 \\
Styrene, CI1 & 4.68 & 4.12 & 3.35 & 3.09 & 0.0999 & 0.1045 & 0.1155 \\
Styrene, CI2 & 5.28 & 4.85 & 4.33 & 4.10 & 0.0353 & 0.0410 & 0.0495 \\
\midrule \multicolumn{5}{l}{MAE (seven intersections)} & 0.0311 & 0.1049 & 0.1133 \\
\bottomrule\end{tabular}\end{table}

\begin{figure}[!htbp]\centering
\includegraphics[width=\linewidth]{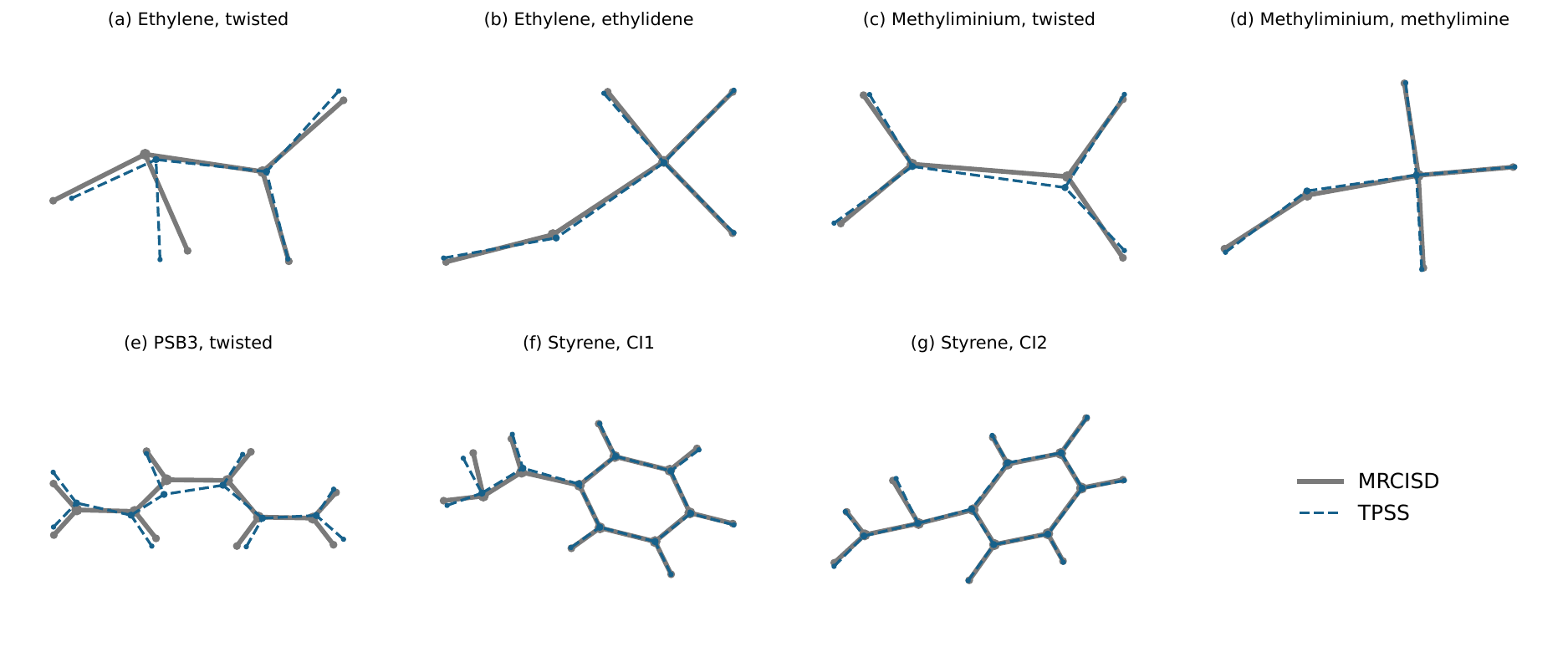}
\caption{Optimized $S_0/S_1$ conical intersection geometries from NT-TDA/TPSS (dashed blue) overlaid on the corresponding MRCISD reference structures (solid gray).\cite{Nikiforov_2014} Both methods used the 6-31+G** basis set.}
\label{fig:crossings}
\end{figure}

Table~\ref{tab:crossings} summarizes the seven optimized MECI geometries and compares them with the MRCISD benchmarks. Although the results show a pronounced functional dependence, the mean RMSDs obtained with all three functionals are around 0.1~\angstrom{} or smaller. For a more direct visual comparison, we show the geometries obtained with TPSS, which gives the largest overall RMSD among the three functionals, overlaid with the corresponding MRCISD reference structures in Figure~\ref{fig:crossings}.

\subsubsection{Planar and Twisted Conical Intersections in Fulvene\newline and the Local Topology of the Twisted MECI}
For fulvene, we fixed the C2--C1--C6--H8 dihedral angle at $180^\circ$ for the planar intersection and relaxed all coordinates for the twisted MECI. We used six functionals, PBE, TPSS, B3LYP, BH\&HLYP, CAM-B3LYP,\cite{Yanai_2004} and M06-2X,\cite{Zhao_2008} with the def2-SVP basis set,\cite{Weigend_2005} a level-5 grid, and a gap tolerance of $10^{-4}\,\Eh$.

\begin{figure}[!htbp]
\centering
\includegraphics[width=\linewidth]{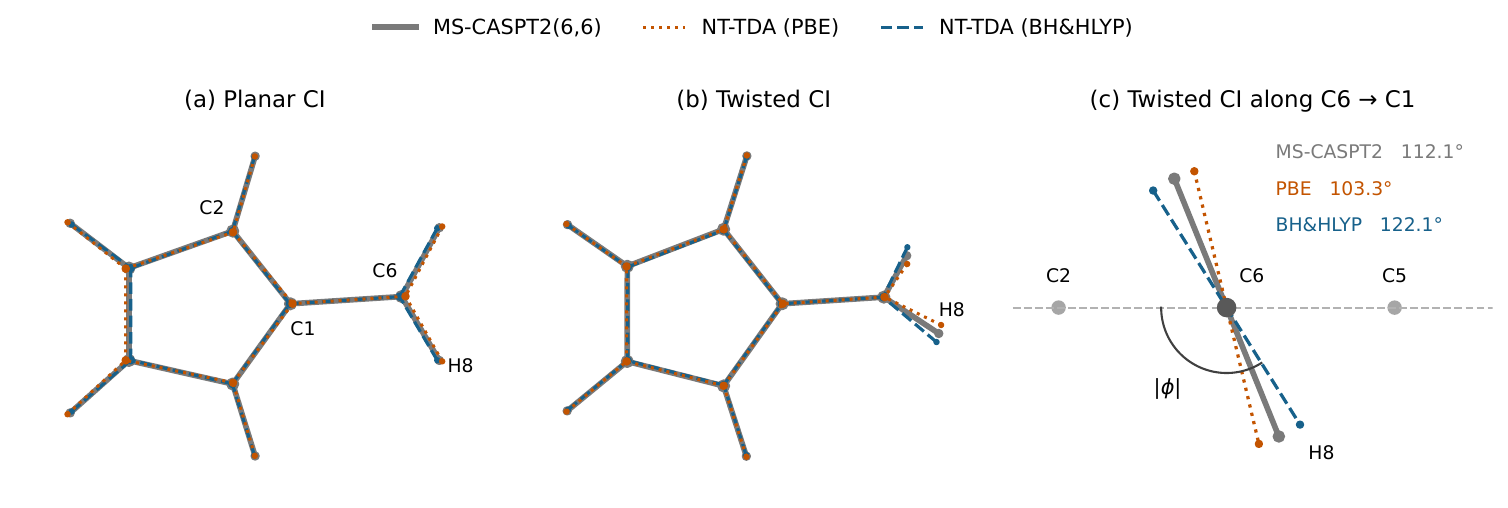}
\caption{Optimized $S_0/S_1$ conical intersection geometries of fulvene with NT-TDA/def2-SVP (PBE, dotted orange, and BH\&HLYP, dashed blue) overlaid on the MS-CASPT2(6,6)/def2-SVP benchmarks (solid gray)\cite{Huang_2025} after rigid alignment on the six carbon atoms. (a) Constrained planar CI ($|\phi|=180^\circ$) with atom labels defining $r(\mathrm{C1{-}C6})$ and $|\phi|=|\angle(\mathrm{C2{-}C1{-}C6{-}H8})|$. (b) Free twisted CI shown from the same oblique viewing direction. (c) End-on projection of the free CI along the $\mathrm{C6\to C1}$ bond axis showing the exocyclic $\mathrm{CH_2}$ twist relative to the five-membered ring plane (horizontal dashed line).}
\label{fig:fulvene-geometries}
\end{figure}

Table~\ref{tab:fulvene-rmsd} compares the optimized geometries with the MS-CASPT2 benchmarks. The carbon-skeleton RMSDs are below 0.04~\angstrom{} for the planar MECI, while those for the freely optimized twisted MECI are around 0.01~\angstrom{} or even smaller. PBE and BH\&HLYP give the largest RMSDs for the planar and twisted intersections, respectively. For a direct visual comparison, Figure~\ref{fig:fulvene-geometries} shows the geometries obtained with both functionals overlaid on the MS-CASPT2 structures.

We further compare the relative energies of the $S_0$ and $S_1$ minima and the two types of MECIs in Table~\ref{tab:fulvene-energy}. Although the relative energies of the MECIs show some functional dependence, all six functionals consistently predict that the free MECI lies 0.3--0.9~eV below the planar MECI, in reasonable agreement with the 0.6~eV energy difference obtained from the high-level method.\cite{Segarra_2026}

\begin{table}[!htbp]
\centering\small
\caption{Fulvene $S_0/S_1$ intersection geometries from NT-TDA/def2-SVP and MS-CASPT2(6,6)/def2-SVP.\cite{Huang_2025} Here $r(\mathrm{C1{-}C6})$ is the exocyclic C--C bond length, $|\phi|=|\angle(\mathrm{C2{-}C1{-}C6{-}H8})|$ is the exocyclic dihedral angle (Figure~\ref{fig:fulvene-geometries}), and the RMSD is calculated over the six carbon atoms after rigid alignment of the carbon skeleton to the corresponding MS-CASPT2(6,6) benchmark.}
\label{tab:fulvene-rmsd}
\begin{tabular}{lrrr}
\toprule
Method & $r(\mathrm{C1{-}C6})$ (\angstrom) & $|\phi|$ (deg) & RMSD (\angstrom) \\
\midrule
\multicolumn{4}{l}{Constrained CI ($|\phi|=180^\circ$)} \\
MS-CASPT2(6,6) & 1.590 & 180.0 & --- \\
PBE & 1.615 & 180.0 & 0.0383 \\
TPSS & 1.613 & 180.0 & 0.0236 \\
B3LYP & 1.598 & 180.0 & 0.0098 \\
BH\&HLYP & 1.571 & 180.0 & 0.0192 \\
CAM-B3LYP & 1.577 & 180.0 & 0.0093 \\
M06-2X & 1.586 & 180.0 & 0.0104 \\
\midrule
\multicolumn{4}{l}{Free CI} \\
MS-CASPT2(6,6) & 1.472 & 112.1 & --- \\
PBE & 1.473 & 103.3 & 0.0085 \\
TPSS & 1.478 & 110.1 & 0.0098 \\
B3LYP & 1.475 & 113.2 & 0.0071 \\
BH\&HLYP & 1.469 & 122.1 & 0.0117 \\
CAM-B3LYP & 1.472 & 118.2 & 0.0082 \\
M06-2X & 1.475 & 109.7 & 0.0073 \\
\bottomrule
\end{tabular}
\end{table}

\begin{table}[!htbp]\centering\small
\caption{Fulvene singlet-state energies (eV) at the optimized $S_0$ and $S_1$ minima and at the free and planar MECIs, relative to the $S_0$ minimum. NT-TDA results use the def2-SVP basis; XMS-CASPT2(6,6)/ANO-L-DZ reference values are from Ref.~\citenum{Segarra_2026}.}
\label{tab:fulvene-energy}
\footnotesize\setlength{\tabcolsep}{3pt}\begin{tabular}{llrrrrr}\toprule
Method & State & $S_0$ minimum & $S_1$ minimum & Free MECI & Planar MECI & Planar CI $-$ Free CI \\ \midrule
XMS-CASPT2(6,6) & $S_0$ & 0.00 & 0.90 & 2.38 & 3.01 & 0.63 \\
 & $S_1$ & 3.25 & 2.38 & 2.38 & 3.01 & 0.63 \\ \midrule
PBE & $S_0$ & 0.00 & 0.71 & 2.72 & 3.57 & 0.85 \\
 & $S_1$ & 3.20 & 2.50 & 2.72 & 3.57 & 0.85 \\
TPSS & $S_0$ & 0.00 & 0.81 & 2.60 & 3.26 & 0.66 \\
 & $S_1$ & 3.24 & 2.46 & 2.60 & 3.26 & 0.66 \\
B3LYP & $S_0$ & 0.00 & 0.89 & 2.61 & 3.16 & 0.55 \\
 & $S_1$ & 3.33 & 2.48 & 2.61 & 3.16 & 0.55 \\
BH\&HLYP & $S_0$ & 0.00 & 1.11 & 2.47 & 2.84 & 0.37 \\
 & $S_1$ & 3.51 & 2.45 & 2.47 & 2.84 & 0.37 \\
CAM-B3LYP & $S_0$ & 0.00 & 1.03 & 2.54 & 2.95 & 0.41 \\
 & $S_1$ & 3.43 & 2.46 & 2.54 & 2.95 & 0.41 \\
M06-2X & $S_0$ & 0.00 & 0.94 & 2.80 & 3.36 & 0.56 \\
 & $S_1$ & 3.53 & 2.63 & 2.80 & 3.37 & 0.56 \\
\bottomrule\end{tabular}\end{table}
Because internal conversion often occurs near conical intersections, it is important to reproduce the local topology of the two surfaces.\cite{Levine_2007} Conventional spin-conserving TDDFT within the TDA generally fails to give the correct double-cone topology at an $S_0/S_1$ intersection.\cite{Minezawa_2009} In NT-TDA, both states are eigenstates of the same excitation matrix.

\begin{figure}[!htbp]
\centering\includegraphics[width=\linewidth]{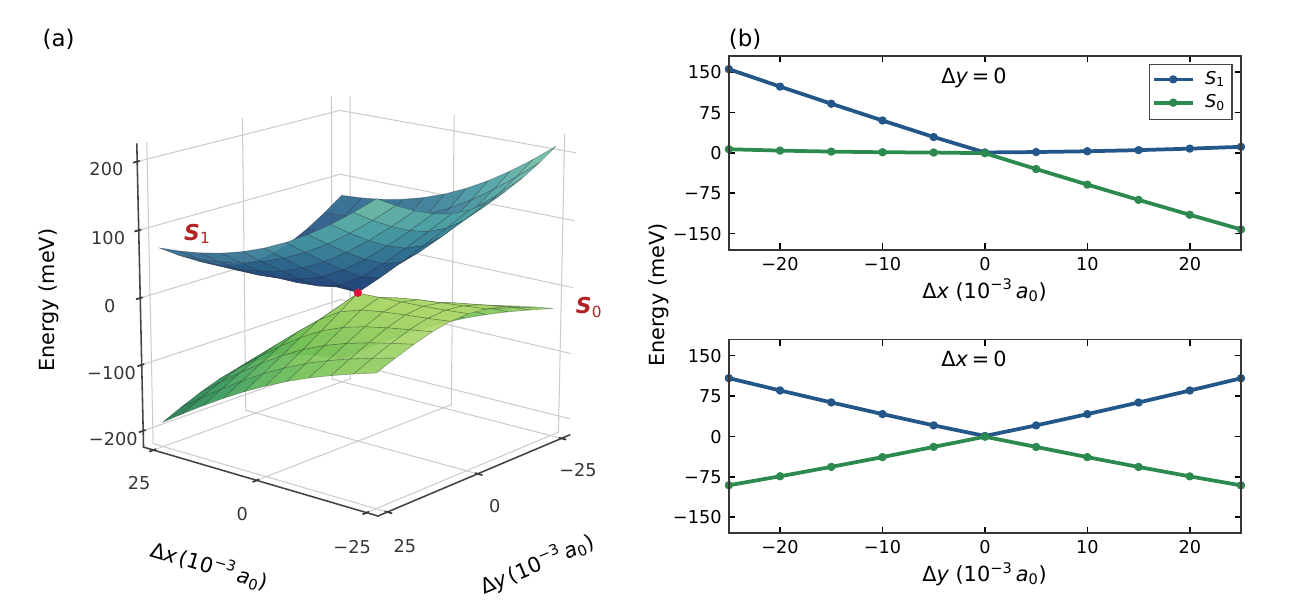}
\caption{NT-TDA/BH\&HLYP/def2-SVP energies near the optimized free conical intersection of fulvene. (a) $S_0$ and $S_1$ surfaces calculated directly at all $11\times11$ points of the branching plane. At the optimized geometry, the level-3 grid gives a residual gap of 1.34~meV ($4.9\times10^{-5}\,\Eh$). (b) Cuts along $\Delta x$ at $\Delta y=0$ (top) and along $\Delta y$ at $\Delta x=0$ (bottom). Both panels use the mean of the two energies at the origin, $[E_{S_0}(0,0)+E_{S_1}(0,0)]/2$, as the energy zero.}
\label{fig:fulvene-local}
\end{figure}

To test whether NT-TDA recovers this topology, we mapped both surfaces around the twisted MECI at the BH\&HLYP/def2-SVP level using a level-3 quadrature grid. We constructed the branching plane as in our work on nonadiabatic couplings in spin-flip TDDFT.\cite{Jing_2026_nac} The first axis follows the difference between the two analytic gradients. We evaluated the nonadiabatic coupling vector by finite differences and used its component perpendicular to the first axis as the second axis (Section~S3 of the Supporting Information). The gap opens approximately linearly on either side of the MECI along both axes, giving the expected double cone (Figure~\ref{fig:fulvene-local}).

\subsection{Minimum-Energy Crossing Points between States of Different Spin}
\label{sec:mecp}
In addition to conical intersections between states of the same spin, we also examine min\-i\-mum-energy crossing points (MECPs) between states of different spin to assess the applicability of the analytic gradients to locating crossings between states of different spin. For neutral $\mathrm{CH_2O}$, the $S_0$ and $T_1$ states were obtained from a triplet reference in the $\Delta S=-1$ and $0$ sectors, respectively. For $\mathrm{CH_2O^+}$, the lowest doublet and quartet were obtained from a doublet reference in the $\Delta S=0$ and $+1$ sectors, respectively.

Unlike the adiabatic gap at a conical intersection, the signed energy difference between states of different spin is smooth at the crossing in the absence of spin--orbit coupling, so the equality constraint can be imposed directly. The MECP was located by minimizing the mean energy of the two states subject to the constraint that their energies are equal. We used sequential least squares programming (SLSQP) with analytic gradients. Convergence required the residual energy gap and the norm of the projected gradient along the crossing seam to be below $10^{-7}\,\Eh$ and $10^{-4}\,\Eh/\text{\AA}$, respectively. Section~S4 of the Supporting Information describes the first- and second-order conditions used to verify the MECPs. Section~S5 lists the Cartesian coordinates of the optimized structures.

\subsubsection{Singlet--Triplet MECP of $\mathrm{CH_2O}$}
\begin{figure}[htbp]\centering
\includegraphics[width=.94\linewidth]{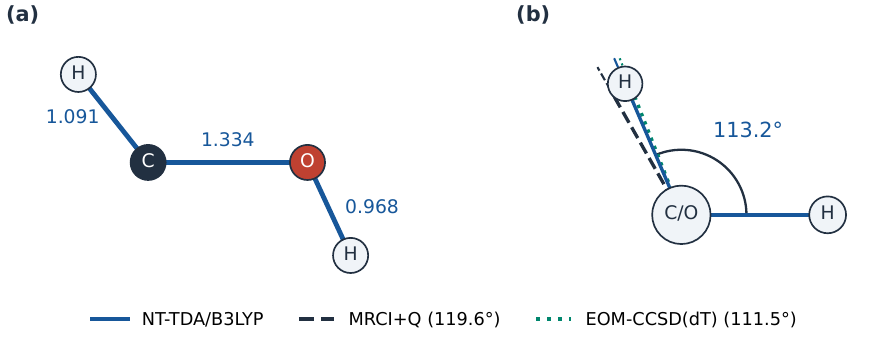}
\caption{$S_0/T_1$ crossing at NT-TDA/B3LYP/cc-pVTZ. (a) Optimized B3LYP geometry with bond lengths in \angstrom{}. (b) View along C--O with the C--H bond defining the horizontal axis. The three O--H directions show the calculated torsion and the two literature values.\cite{Shepler_2008_h2co}}
\label{fig:hcoh}
\end{figure}

Figure~\ref{fig:hcoh} shows the geometry of the $S_0/T_1$ MECP, which lies in the twisted \textit{trans}-hydroxy\-methylene ($\mathrm{HCOH}$) region. The H--C--O--H dihedral angle obtained with B3LYP is also in good agreement with the EOM-CCSD(dT) and MRCI+Q results.\cite{Shepler_2008_h2co,Fu_2011_h2co} Table~\ref{tab:hcoh_nonlinear_crossings} summarizes the MECP geometric parameters obtained with the six functionals. The results show good consistency among the different functionals and with the two high-level benchmarks. These findings demonstrate the applicability of NT-TDA to locating MECPs between states of different spin.

\begin{table}[htbp]\centering\footnotesize\setlength{\tabcolsep}{3.4pt}

\caption{$S_0/T_1$ MECPs of $\mathrm{CH_2O}$ (NT-TDA/cc-pVTZ). $\Delta E_{\rm X}=\bar E(\bm R_{\rm X})-E_{S_0}(\bm R_{S_0})$ in eV. Lengths are in \angstrom{} and angles in degrees. Reference structures are from MRCI+Q/aug-cc-pVTZ and EOM-CCSD(dT)/cc-pVTZ.\cite{Shepler_2008_h2co}}
\label{tab:hcoh_nonlinear_crossings}
\begin{tabular}{lrrrrrrr}
\toprule
Method & $r_{\rm CO}$ & $r_{\rm CH}$ & $r_{\rm OH}$ & $\angle\mathrm{HCO}$ & $\angle\mathrm{COH}$ & $|\tau_{\rm HCOH}|$ & $\Delta E_{\rm X}$ \\
\midrule
MRCI+Q & 1.344 & 1.093 & 0.968 & 122.9 & 110.7 & 119.6 & --- \\
EOM-CCSD(dT) & 1.346 & 1.090 & 0.968 & 124.0 & 110.4 & 111.5 & --- \\
\midrule
PBE & 1.339 & 1.100 & 0.978 & 122.0 & 111.3 & 113.5 & 3.58 \\
TPSS & 1.345 & 1.096 & 0.975 & 121.7 & 111.0 & 115.9 & 3.43 \\
B3LYP & 1.334 & 1.091 & 0.968 & 122.4 & 111.9 & 113.2 & 3.54 \\
PBE0 & 1.328 & 1.090 & 0.964 & 122.6 & 111.3 & 116.4 & 3.44 \\
BH\&HLYP & 1.324 & 1.081 & 0.955 & 122.7 & 111.9 & 115.6 & 3.43 \\
CAM-B3LYP & 1.329 & 1.089 & 0.966 & 122.6 & 112.0 & 114.7 & 3.51 \\
\bottomrule
\end{tabular}
\end{table}

\subsubsection{Doublet--Quartet MECP of $\mathrm{CH_2O^+}$}
\begin{figure}[htbp]\centering
\includegraphics[width=.87\linewidth]{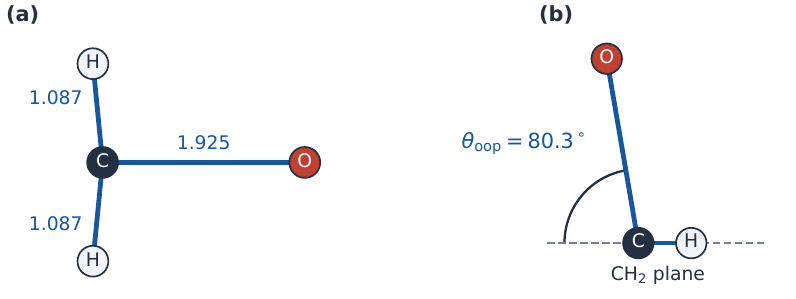}
\caption{Doublet--quartet crossing of $\mathrm{CH_2O^+}$ at NT-TDA/B3LYP/cc-pVTZ. (a) Optimized B3LYP geometry with bond lengths in \angstrom{}. (b) View along H--H. The two hydrogen atoms overlap in this projection. The dashed line marks the $\mathrm{CH_2}$ plane, and the arc measures the angle between this plane and the C--O bond.}
\label{fig:dq}
\end{figure}

Figure~\ref{fig:dq} shows the geometry of the doublet--quartet MECP of $\mathrm{CH_2O^+}$. At the crossing point, the C--O bond is nearly perpendicular to the $\mathrm{CH_2}$ plane. Table~\ref{tab:ch2o_cation_dq_mecp} summarizes the MECP geometric parameters and relative energies obtained with the six functionals. Although the results show some variation among the functionals, all yield reasonable crossing geometries. The MECP optimizations converged for all six functionals.

\begin{table}[htbp]\centering\footnotesize\setlength{\tabcolsep}{3.4pt}

\caption{Doublet--quartet MECPs of $\mathrm{CH_2O^+}$ (NT-TDA/cc-pVTZ). $\theta_{\rm oop}$ is the angle between the C--O bond and the $\mathrm{CH_2}$ plane, as illustrated in Figure~\ref{fig:dq}(b). $\Delta E_{\rm X}=\bar E(\bm R_{\rm X})-E_{D_0}(\bm R_{D_0})$ in eV. Lengths are in \angstrom{} and angles in degrees.}
\label{tab:ch2o_cation_dq_mecp}
\begin{tabular}{lrrrrrr}
\toprule
Method & $r_{\rm CO}$ & $r_{\rm CH}$ & $\angle\mathrm{HCO}$ & $\angle\mathrm{HCH}$ & $\theta_{\rm oop}$ & $\Delta E_{\rm X}$ \\
\midrule
PBE & 2.038 & 1.095 & 98.4 & 127.2 & 70.8 & 6.12 \\
TPSS & 1.979 & 1.090 & 96.6 & 126.1 & 75.3 & 5.82 \\
B3LYP & 1.925 & 1.087 & 94.9 & 119.8 & 80.3 & 6.17 \\
PBE0 & 1.883 & 1.089 & 94.5 & 116.8 & 81.5 & 6.31 \\
CAM-B3LYP & 1.881 & 1.087 & 92.7 & 114.1 & 85.0 & 6.58 \\
BH\&HLYP & 1.827 & 1.082 & 90.3 & 107.2 & 89.6 & 6.91 \\
\bottomrule
\end{tabular}
\end{table}

\section{Conclusions}
\label{sec:conclusions}
We have developed a unified analytic-gradient framework for NT-TDA that applies to general exchange--correlation functionals and to reference states with arbitrary spin quantum number $S$, including both even- and odd-electron systems. The same framework treats all three spin sectors, $\Delta S=-1$, $0$, and $+1$, using a common Lagrangian formulation for the response of the reference orbitals. In addition, NT-TDA treats the state that the reference determinant is meant to describe and the other target states within the same TDA framework, so processes involving the reference state fall under the same gradient formulas. The NT-TDA excitation energy and its analytic gradient have the same formal scaling with system size as their conventional TDA counterparts, and are therefore suitable for routine calculations.

We used the analytic gradients to optimize target states in all three spin sectors and to locate minimum-energy crossing points between states of the same spin (MECIs) and of different spin (MECPs). The analytic gradients agree well with finite-difference gradients. In the geometry and intersection benchmarks, NT-TDA reproduces the reversal of bond-length alternation in the $2\,{}^1A_g$ state of butadiene, and the adiabatic excitation energies of $\mathrm{CH_2O^+}$ agree well with those of the high-level reference. The geometries of the seven $S_0/S_1$ conical intersections are also overall close to the high-level references, although a certain functional dependence remains. Near the conical intersection, NT-TDA gives the correct potential-energy-surface topology, overcoming a weakness of TDA-based TDDFT, which suggests its potential for nonadiabatic molecular dynamics; work on the corresponding analytic nonadiabatic couplings is under way. In addition, the SAOSCF approach employed in this work effectively alleviates the numerical instability of the $\bm F^{\downarrow\downarrow}$ matrix elements in SCF calculations for fully spin-polarized systems without spin-down electrons. This improvement may enable a more robust description of H-atom dissociation. Finally, the ability to locate MECPs provides a basis for studying intersystem crossing (ISC). Combined with spin--orbit coupling, the present analytic-gradient framework may offer new opportunities for the theoretical study of ISC and reverse ISC (RISC), and related work is in progress.

\section*{Supporting Information}
The Supporting Information follows the references and includes finite-difference tests of analytic gradients for odd-electron systems, convergence tests for conical intersections, construction of the branching plane for fulvene, stationarity and curvature tests for spin crossings, and Cartesian coordinates of optimized structures.

\begin{acknowledgement}
This work was supported by the National Natural Science Foundation of China (22373004).
\end{acknowledgement}

\section*{Data Availability Statement}
The NEST software package used for the calculations reported in this work is openly available at \url{https://github.com/NonDFT/NEST}. The data and scripts needed to reproduce these calculations, including the input and output files, are available in the NEST-publication-data repository at \url{https://github.com/NonDFT/NEST-publication-data}.

\appendix

\section{Explicit NT-TDA matrix elements}
\label{app:tables}

Tables~\ref{tab:nttda_sfd} and~\ref{tab:nttda_sc} list the NT-TDA matrix elements after kernel reconstruction for the $\Delta S=-1$ and $\Delta S=0$ sectors, respectively. We use the spin-adapted formulation of Li and Liu\cite{Li_2010_saos1} and the notation of Qin et al.\cite{Qin_2026_nttda} The $\Delta S=+1$ sector contains only the CV--CV block given in Eq.~\eqref{eq:plus_one}. In each table, the two entries in the block label identify the types of the row and column configurations $M$ and $N$ in Eq.~\eqref{eq:linear_nttda_matrix}, respectively. In Table~\ref{tab:nttda_sc}, CV0 and CV denote closed-to-virtual excitations generated by rank-zero and rank-one tensor operators, respectively. OO denotes the reference configuration and thus carries no orbital indices.

\begin{table}[H]
  \centering
  \caption{Matrix elements of the NT-TDA $\bm A$ matrix for the $\Delta S=-1$ ($S_t=S-1$, $S\geq 1$) sector, adapted from Ref.~\citenum{Qin_2026_nttda}. Lower-triangle blocks follow by symmetry.}
  \label{tab:nttda_sfd}
  \footnotesize
  \renewcommand{\arraystretch}{1.28}
  \begin{tabular}{@{}ll@{}}
    \toprule
    Block & Matrix elements \\
    \midrule
    CV--CV & $A_{ai,bj} = \delta_{ij}(F^0_{ab}-\Fzt_{ab}) - \delta_{ab}(F^0_{ji}+\Fzt_{ji}) - \frac{1}{S}\delta_{ij}\Fzt_{ab} - \frac{1}{S}\delta_{ab}\Fzt_{ji} + \Kref_{ai,bj}$ \\
    CV--CO & $A_{ai,uj} = \sqrt{\frac{2S+1}{2S}}\,\delta_{ij}(F^0_{au}-\Fzt_{au}) + \sqrt{\frac{2S+1}{2S}}\,\Kref_{ai,uj}$ \\
    CV--OV & $A_{ai,bu} = -\sqrt{\frac{2S+1}{2S}}\,\delta_{ab}(F^0_{ui}+\Fzt_{ui}) + \sqrt{\frac{2S+1}{2S}}\,\Kref_{ai,bu}$ \\
    CO--CO & $A_{mi,uj} = \delta_{ij}(F^0_{mu}-\Fzt_{mu}) - \delta_{mu}(F^0_{ji}+\Fzt_{ji}) - \frac{2}{2S-1}\delta_{mu}\Fzt_{ji} + \Kref_{mi,uj} + \frac{1}{2S-1}\Kref_{mu,ij}$ \\
    CO--OV & $A_{mi,bu} = -\frac{1}{2S-1}\Kref_{mb,iu} + \frac{2S}{2S-1}\Kref_{mi,bu}$ \\
    OV--OV & $A_{am,bu} = \delta_{mu}(F^0_{ab}-\Fzt_{ab}) - \delta_{ab}(F^0_{um}+\Fzt_{um}) - \frac{2}{2S-1}\delta_{mu}\Fzt_{ab} + \Kref_{am,bu} + \frac{1}{2S-1}\Kref_{ab,mu}$ \\
    OO--CV & $A_{mn,bj} = -\sqrt{\frac{2S+1}{2S-1}}\frac{1}{S}\delta_{nm}\Fzt_{jb} + \sqrt{\frac{2S+1}{2S-1}}\,\Kref_{mn,bj}$ \\
    OO--CO & $A_{mn,uj} = -\sqrt{\frac{2S}{2S-1}}\,\delta_{um}(F^0_{jn}+\Fzt_{jn}) + \frac{1}{\sqrt{2S(2S-1)}}\,\delta_{nm}(F^0_{ju}-\Fzt_{ju}) + \sqrt{\frac{2S}{2S-1}}\,\Kref_{mn,uj}$ \\
    OO--OV & $A_{mn,bu} = \sqrt{\frac{2S}{2S-1}}\,\delta_{nu}(F^0_{mb}-\Fzt_{mb}) - \frac{1}{\sqrt{2S(2S-1)}}\,\delta_{mn}(F^0_{ub}+\Fzt_{ub}) + \sqrt{\frac{2S}{2S-1}}\,\Kref_{mn,bu}$ \\
    OO--OO & $A_{mn,uv} = \delta_{vn}(F^0_{mu}-\Fzt_{mu}) - \delta_{mu}(F^0_{vn}+\Fzt_{vn}) + \Kref_{mn,uv}$ \\
    \bottomrule
  \end{tabular}
\end{table}

\begin{table}[H]
  \centering
  \caption{Matrix elements of the NT-TDA $\bm A$ matrix for the $\Delta S=0$ ($S_t=S$) sector, adapted from Ref.~\citenum{Qin_2026_nttda}. Lower-triangle blocks follow by symmetry.}
  \label{tab:nttda_sc}
  \footnotesize
  \renewcommand{\arraystretch}{1.28}
  \begin{tabular}{@{}ll@{}}
    \toprule
    Block & Matrix elements \\
    \midrule
    CV0--CV0 & $A_{ai,bj} = \delta_{ij}F^0_{ab} - \delta_{ab}F^0_{ji} + \Kref_{ai,bj} - 2\Kref_{ab,ij}$ \\
    CV0--CV  & $A_{ai,bj} = -\sqrt{\frac{S+1}{S}}\,\delta_{ij}\Fzt_{ab} + \sqrt{\frac{S+1}{S}}\,\delta_{ab}\Fzt_{ji}$ \\
    CV0--CO  & $A_{ai,vj} = \frac{1}{\sqrt{2}}\,\delta_{ij}(F^0_{av}-\Fzt_{av}) + \frac{1}{\sqrt{2}}\,\Kref_{ai,vj} - \sqrt{2}\,\Kref_{av,ij}$ \\
    CV0--OV  & $A_{ai,bv} = \frac{1}{\sqrt{2}}\,\delta_{ab}(F^0_{vi}+\Fzt_{vi}) - \frac{1}{\sqrt{2}}\,\Kref_{ai,bv} + \sqrt{2}\,\Kref_{ab,iv}$ \\
    CV--CV   & $A_{ai,bj} = \delta_{ij}\bigl(F^0_{ab}-\frac{1}{S}\Fzt_{ab}\bigr) - \delta_{ab}\bigl(F^0_{ji}+\frac{1}{S}\Fzt_{ji}\bigr) + \Kref_{ai,bj}$ \\
    CV--CO   & $A_{ai,vj} = \sqrt{\frac{S+1}{2S}}\,\delta_{ij}(F^0_{av}-\Fzt_{av}) + \sqrt{\frac{S+1}{2S}}\,\Kref_{ai,vj}$ \\
    CV--OV   & $A_{ai,bv} = -\sqrt{\frac{S+1}{2S}}\,\delta_{ab}(F^0_{vi}+\Fzt_{vi}) + \sqrt{\frac{S+1}{2S}}\,\Kref_{ai,bv}$ \\
    CO--CO   & $A_{ui,vj} = \delta_{ij}(F^0_{uv}-\Fzt_{uv}) - \delta_{uv}(F^0_{ji}-\Fzt_{ji}) + \Kref_{ui,vj} - \Kref_{uv,ij}$ \\
    CO--OV   & $A_{ui,bv} = \Kref_{ub,iv}$ \\
    OV--OV   & $A_{au,bv} = \delta_{uv}(F^0_{ab}+\Fzt_{ab}) - \delta_{ab}(F^0_{vu}+\Fzt_{vu}) + \Kref_{au,bv} - \Kref_{ab,uv}$ \\
    OO--CV0  & $A_{\mathrm{OO},bj} = -\sqrt{2}\,F^0_{jb}$ \\
    OO--CV   & $A_{\mathrm{OO},bj} = 2\sqrt{\frac{S+1}{2S}}\,\Fzt_{jb}$ \\
    OO--CO   & $A_{\mathrm{OO},vj} = -(F^0_{jv}-\Fzt_{jv})$ \\
    OO--OV   & $A_{\mathrm{OO},bv} = F^0_{vb}+\Fzt_{vb}$ \\
    OO--OO   & $A_{\mathrm{OO},\mathrm{OO}} = 0$ \\
    \bottomrule
  \end{tabular}
\end{table}

\newpage
To illustrate how to obtain $c$ and $d$, consider the CV--CV block in Table~\ref{tab:nttda_sc}.
For $M=(\mathrm{CV},ai)$ and $N=(\mathrm{CV},bj)$, the matrix element is
\begin{equation}
 A^0_{MN}=\delta_{ij}\left(F^0_{ab}-\frac{1}{S}\Fzt_{ab}\right)
 -\delta_{ab}\left(F^0_{ji}+\frac{1}{S}\Fzt_{ji}\right)+\Kref_{ai,bj}.
 \label{eq:cv_block}
\end{equation}
Substituting Eq.~\eqref{eq:reconstructed_splitting} into Eq.~\eqref{eq:cv_block} gives
\begin{align}
 A^0_{MN}
 &=\delta_{ij}F^0_{ab}-\delta_{ab}F^0_{ji}+\Kref_{ai,bj}\notag\\
 &\quad-\frac{1}{2S}\sum_{u\in\mathrm{Open}}
 \left(\delta_{ij}\Kref_{ab,uu}+\delta_{ab}\Kref_{ji,uu}\right).
 \label{eq:cv_expanded}
\end{align}
Comparison with Eq.~\eqref{eq:linear_nttda_matrix} shows that the two Fock matrix elements determine $c$. Both the explicit kernel term $\Kref_{ai,bj}$ and the two terms arising from the spin splitting contribute to $d$. Table~\ref{tab:cv_coefficients} lists the coefficients before symmetrization. All other coefficients vanish.

\begin{table}[H]
\centering
\caption{Coefficients in Eq.~\eqref{eq:cv_expanded} before symmetrization for the $\Delta S=0$ CV--CV block. The index $u$ runs over all singly occupied orbitals.}
\label{tab:cv_coefficients}
\renewcommand{\arraystretch}{1.35}
\begin{tabular*}{0.94\linewidth}{@{\extracolsep{\fill}}cccc@{}}
\toprule
Coefficient & Orbital indices & Matrix element & Value \\
\midrule
$c_{MN}^{0,pq}$ & $ab$ & $F^0_{ab}$ & $\delta_{ij}$ \\
 & $ji$ & $F^0_{ji}$ & $-\delta_{ab}$ \\
\midrule
$d_{MN}^{0,pqrs}$ & $ai,bj$ & $\Kref_{ai,bj}$ & $1$ \\
 & $ab,uu$ & $\Kref_{ab,uu}$ & $-\delta_{ij}/(2S)$ \\
 & $ji,uu$ & $\Kref_{ji,uu}$ & $-\delta_{ab}/(2S)$ \\
\bottomrule
\end{tabular*}
\end{table}

Since $F^0_{pq}=F^0_{qp}$, averaging the coefficients of equivalent Fock matrix elements leaves $A_{MN}^{\Delta S}$ unchanged. For example, when $a\ne b$, we can write the contribution $\delta_{ij}F^0_{ab}$ in Table~\ref{tab:cv_coefficients} as $\delta_{ij}(F^0_{ab}+F^0_{ba})/2$ and thus choose $c_{MN}^{0,ab}=c_{MN}^{0,ba}=\delta_{ij}/2$. Similarly, the permutation symmetries $\Kref_{pq,rs}=\Kref_{rs,pq}=\Kref_{qp,sr}$ allow us to symmetrize $d$. For each pair of configurations $M,N$ in each spin sector, we therefore choose
\begin{equation}
\begin{aligned}
 c_{MN}^{\Delta S,pq}&=c_{MN}^{\Delta S,qp},\\
 d_{MN}^{\Delta S,pqrs}&=d_{MN}^{\Delta S,rspq}
 =d_{MN}^{\Delta S,qpsr}=d_{MN}^{\Delta S,srqp}.
\end{aligned}
\label{eq:coefficient_symmetry}
\end{equation}

\section{Energy functionals and SCF optimization\protect\newline of the SAO reference}
\label{app:aoc}

This Appendix explains why we adopt the spin-averaged occupation (SAO) scheme for SCF calculations and how the orbitals are optimized and the reference-state energy is evaluated within this scheme.

When conventional ROKS is used for SCF calculations, the $\bm F^{\downarrow\downarrow}$ matrix element associated with the singly occupied $1s$ orbital may exhibit severe numerical anomalies for the hydrogen atom and other systems without spin-down electrons. For example, Table~\ref{aoc:hscf} presents the corresponding results for the hydrogen atom with the PBE functional.\cite{Perdew_1996} This anomaly can propagate into subsequent NT-TDA calculations, leading to an unphysical excitation energy of $-368$~eV in the $\Delta S=0$ sector. To mitigate this problem, we adopt the SAOSCF scheme to optimize the orbitals and then evaluate the reference-state energy using the high-spin occupation pattern with the optimized orbitals. The following sections present the SAO energy functional and the corresponding orbital optimization procedure.

\begin{table}[htbp]
  \centering
  \caption{Fock expectation values on the occupied $1s$ orbital (a.u.) for H at PBE/cc-pVTZ.
  For ROKS and UKS,
  $\varepsilon^\sigma_{1s}=\langle\phi_{1s}|F^{\sigma\sigma}|\phi_{1s}\rangle$,
  where $\phi_{1s}$ is the occupied spin-up orbital. The lowest
  canonical spin-down orbital energy in UKS is $1.2716$~a.u.}
  \label{aoc:hscf}
  \begin{tabular}{@{}lrr@{}}
    \toprule
    Method & $\varepsilon^\uparrow_{1s}$ & $\varepsilon^\downarrow_{1s}$ \\
    \midrule
    ROKS   & $-0.2776$ & $28.8785$ \\
    UKS    & $-0.2776$ & $28.8785$ \\
    \bottomrule
  \end{tabular}
\end{table}

We consider a high-spin ($S_z=S$) single-determinant reference state, described by the spin-resolved density matrices $D^{\uparrow\uparrow}$ and $D^{\downarrow\downarrow}$, or equivalently by $D^0$ and $D^z$ via:
\begin{align}
D^0_{\mu\nu}
&=D^{\uparrow\uparrow}_{\mu\nu}+D^{\downarrow\downarrow}_{\mu\nu}
=2\sum_i C_{\mu i}C_{\nu i}+\sum_u C_{\mu u}C_{\nu u},\\
D^z_{\mu\nu}
&=D^{\uparrow\uparrow}_{\mu\nu}-D^{\downarrow\downarrow}_{\mu\nu}
=\sum_u C_{\mu u}C_{\nu u}.
\end{align}
Here $i$ and $u$ denote doubly and singly occupied orbitals, respectively.  The reference energy for a global hybrid functional with exact-exchange fraction $c_x$ is
\begin{equation}
E^{\mathrm{ROREF}}(D^0,D^z)
=E_{\mathrm{NN}}+\sum_{\mu\nu}h_{\mu\nu}D^0_{\mu\nu}
+E^{\mathrm{coul}}(D^0)+E^{\mathrm{xc}}(D^0, D^z),
\label{aoc:ks}
\end{equation}
where the Coulomb and exchange--correlation energies are given by
\begin{align}
 E^{\mathrm{coul}}(D^0)
 &=\frac12\sum_{\mu\nu\lambda\eta}(\mu\nu|\lambda\eta)
 D^0_{\mu\nu}D^0_{\lambda\eta},\label{eq:ro_coulomb}\\
 E^{\mathrm{xc}}(D^0,D^z)
 &=E^{\mathrm{pure}}(D^0,D^z)+c_x E^{\mathrm{HFx}}(D^0,D^z).
 \label{eq:ro_xc}
\end{align}
Here $E^{\mathrm{pure}}$ denotes the semilocal contribution, and the exact exchange energy is\cite{Wang_2026_wires}
\begin{equation}
 E^{\mathrm{HFx}}(D^0,D^z)
 =-\frac14\sum_{\mu\nu\lambda\eta}(\mu\lambda|\nu\eta)
 \left(D^0_{\mu\nu}D^0_{\lambda\eta}+D^z_{\mu\nu}D^z_{\lambda\eta}\right).
 \label{eq:ro_hfx}
\end{equation}
This is the conventional ROKS energy functional for a high-spin single-determinant reference. The same treatment can be readily extended to range-separated hybrid functionals and is not discussed further here. Differentiating the reference energy in Eq.~\eqref{aoc:ks} with respect to each spin block gives the Fock matrices at the high-spin density,
\begin{equation}
\begin{aligned}
 F^{\mathrm{ROREF},\sigma\sigma}_{\mu\nu}
 &=\frac{\partial E^{\mathrm{ROREF}}}{\partial D^{\sigma\sigma}_{\mu\nu}}\\
 &=h_{\mu\nu}+\sum_{\lambda\eta}(\mu\nu|\lambda\eta)D^0_{\lambda\eta}
 -c_x\sum_{\lambda\eta}(\mu\lambda|\nu\eta)D^{\sigma\sigma}_{\lambda\eta}
 +\frac{\partial E^{\mathrm{pure}}}{\partial D^{\sigma\sigma}_{\mu\nu}}.
\end{aligned}
\label{eq:ro_fock}
\end{equation}
However, as illustrated by the hydrogen atom, numerical anomalies may arise in the spin-dependent Fock matrices evaluated at the high-spin density.

To address this problem, we adopt the idea of spin-averaged occupations. It is worth noting that this idea is not new. The use of fractional occupations to generate common spatial orbitals for open-shell systems has a long history. In the half-electron method of Dewar and co-workers, an unpaired electron is represented by two half-electrons of opposite spin in the SCF procedure, followed by a correction to the total energy.\cite{dewarGroundStates1968} A related strategy has been employed in ligand-field density functional theory (LFDFT), where spin-restricted orbitals are optimized with average-of-configuration occupations and subsequently kept frozen in evaluating the energies of individual Slater determinants using spin-polarized DFT.\cite{atanasovNewInsights2003,atanasovModelingProperties2005} These approaches share the idea of separating orbital optimization from the evaluation of state-specific energies.

Following the same idea of separating orbital optimization from the evaluation of state-specific energies, we optimize the common spatial orbitals using spin-averaged occupations. For a given set of spatial orbitals, the total density matrix \(D^0\) remains unchanged, while the spin-density matrix \(D^z\) is set to zero. The energy functional used for orbital optimization is thus
\begin{equation}
E^{\mathrm{SAO}}(D^0)=E^{\mathrm{ROREF}}(D^0,D^z=0).
\label{eq:esao}
\end{equation}
We refer to this procedure as spin-averaged-occupation SCF (SAOSCF). Since approximate density functionals generally violate the fractional-spin constancy condition\cite{cohenFractionalSpins2008}, the energy evaluated at the spin-averaged density need not equal that of the corresponding high-spin state. The reference energy is therefore evaluated using \(E^{\mathrm{ROREF}}(D^0,D^z)\) with the high-spin occupations of the SAOSCF-optimized orbitals.

The Fock matrix governing the SAOSCF orbital optimization is given by
\begin{equation}
\begin{aligned}
F^{\mathrm{SAO}}_{\mu\nu}
&=F^0_{\mu\nu}=\frac{\partial{E^{\mathrm{SAO}}}}{\partial{D^0_{\mu\nu}}}\\
&=h_{\mu\nu}+\sum_{\lambda\eta}(\mu\nu|\lambda\eta)D^0_{\lambda\eta}
-\frac{c_x}{2}\sum_{\lambda\eta}(\mu\lambda|\nu\eta)D^0_{\lambda\eta}
+\frac{\partial E^{\mathrm{pure}}(D^0,0)}{\partial D^0_{\mu\nu}}.
\end{aligned}
\label{aoc:fock}
\end{equation}

At fixed orbital occupations, the common spatial orbitals are obtained by self-consistently solving the generalized eigenvalue equation
\begin{equation}
F^{\mathrm{SAO}}C=SC\varepsilon^{\mathrm{SAO}},
\label{eq:scf}
\end{equation}
where \(S\) is the AO overlap matrix and \(\varepsilon^{\mathrm{SAO}}\) is the diagonal matrix of orbital energies.

For the hydrogen atom considered above, SAOSCF yields a common canonical \(1s\) orbital energy of \(-0.2358\) a.u. and a lowest NT-TDA root of \(-0.0417\) eV in the \(\Delta S=0\) sector, thereby removing the large spurious negative excitation energies.

\section{Evaluation of $Y_{qp}$ and $Q_{qp}$}
\label{app:orbital_response}

\subsection{Evaluation of $Y_{qp}$}
For the high-spin restricted open-shell reference, the two spin blocks of the density matrix are
\begin{align}
 D^{\uparrow\uparrow}_{\mu\nu}
 &=\sum_i C_{\mu i}C_{\nu i}+\sum_u C_{\mu u}C_{\nu u},\label{eq:ro_density_alpha}\\*
 D^{\downarrow\downarrow}_{\mu\nu}
 &=\sum_i C_{\mu i}C_{\nu i}.\label{eq:ro_density_beta}
\end{align}

At fixed nuclear coordinates and orbital occupations, we differentiate Eqs.~\eqref{eq:ro_density_alpha} and~\eqref{eq:ro_density_beta} with respect to the orbital coefficients. Using the definition in Eq.~\eqref{eq:ro_fock} and the symmetry of the Fock matrices, we obtain
\begin{align}
 \frac{\partial E^{\mathrm{ROREF}}}{\partial C_{\mu i}}
 &=2\sum_\nu\left(F^{\mathrm{ROREF},\uparrow\uparrow}_{\mu\nu}
 +F^{\mathrm{ROREF},\downarrow\downarrow}_{\mu\nu}\right)C_{\nu i},\label{eq:ro_coeff_closed}\\*
 \frac{\partial E^{\mathrm{ROREF}}}{\partial C_{\mu u}}
 &=2\sum_\nu F^{\mathrm{ROREF},\uparrow\uparrow}_{\mu\nu}C_{\nu u},\label{eq:ro_coeff_open}\\*
 \frac{\partial E^{\mathrm{ROREF}}}{\partial C_{\mu a}}
 &=0.\label{eq:ro_coeff_virtual}
\end{align}
Substitution into Eq.~\eqref{eq:y_definition} gives
\begin{equation}
 \begin{aligned}
 Y_{qi}&=F^{\mathrm{ROREF},\uparrow\uparrow}_{qi}
          +F^{\mathrm{ROREF},\downarrow\downarrow}_{qi},\\
 Y_{qu}&=F^{\mathrm{ROREF},\uparrow\uparrow}_{qu},\\
 Y_{qa}&=0.
 \end{aligned}
 \label{eq:reference_Q}
\end{equation}

\subsection{Evaluation of $Q_{qp}$}
Substituting Eqs.~\eqref{eq:linear_nttda_matrix} and~\eqref{eq:excitation_G} into Eq.~\eqref{eq:q_definition} at fixed excitation amplitudes gives
\begin{equation}
 \begin{aligned}
 Q_{qp}={}&\frac12\sum_{MN}X_M X_N\bigg(
 \sum_{rs}c_{MN}^{\Delta S,rs}\sum_\mu C_{\mu q}
 \frac{\partial F^0_{rs}}{\partial C_{\mu p}}\\
 &+\sum_{rsr's'}d_{MN}^{\Delta S,rsr's'}\sum_\mu C_{\mu q}
 \frac{\partial\Kref_{rs,r's'}}{\partial C_{\mu p}}\bigg).
 \end{aligned}
 \label{eq:Q_expansion}
\end{equation}
Thus, we need only the derivatives of $F^0_{rs}$ and $\Kref_{rs,r's'}$ with respect to the orbital coefficients.

Consider first $F^0_{rs}=\sum_{\lambda\eta}C_{\lambda r}C_{\eta s}F^0_{\lambda\eta}$. The AO matrix element $F^0_{\lambda\eta}$ depends on the orbital coefficients only through the total density matrix. From $D^0_{\lambda\eta}=\sum_r f_r C_{\lambda r}C_{\eta r}$, we have
\begin{equation}
 \sum_\mu C_{\mu q}\frac{\partial D^0_{\lambda\eta}}{\partial C_{\mu p}}
 =f_p(C_{\lambda q}C_{\eta p}+C_{\lambda p}C_{\eta q}).
 \label{eq:projected_density}
\end{equation}
Applying the chain rule and using the definition of $K^{\mathrm{SAO}}$ in Eq.~\eqref{eq:charge_kernel}, we obtain
\begin{equation}
 \sum_\mu C_{\mu q}\frac{\partial F^0_{rs}}{\partial C_{\mu p}}
 =\delta_{rp}F^0_{qs}+\delta_{sp}F^0_{rq}
 +f_p\left(K^{\mathrm{SAO}}_{rs,qp}+K^{\mathrm{SAO}}_{rs,pq}\right).
 \label{eq:projected_fock}
\end{equation}
The first two terms arise from differentiating $C_{\lambda r}$ and $C_{\eta s}$, respectively, and the last term from differentiating $F^0_{\lambda\eta}$.

Similarly, to evaluate the derivative of $\Kref_{rs,r's'}$, we define the derivative of the reference kernel with respect to the total density matrix as\cite{Li_2025_sfgrad}
\begin{equation}
 g^{\mathrm{Ref}}_{\mu\nu,\lambda\eta,\kappa\zeta}
 \equiv\frac{\partial\Kref_{\mu\nu,\lambda\eta}}{\partial D^0_{\kappa\zeta}}.
 \label{eq:kref_third}
\end{equation}
Differentiating the four molecular orbitals in $\Kref_{rs,r's'}$ and using Eqs.~\eqref{eq:projected_density} and~\eqref{eq:kref_third}, we obtain
\begin{equation}
 \begin{aligned}
 \sum_\mu C_{\mu q}\frac{\partial\Kref_{rs,r's'}}{\partial C_{\mu p}}
 &=\delta_{rp}\Kref_{qs,r's'}+\delta_{sp}\Kref_{rq,r's'}
 +\delta_{r'p}\Kref_{rs,qs'}+\delta_{s'p}\Kref_{rs,r'q}\\
 &\quad+f_p
 \left(g^{\mathrm{Ref}}_{rs,r's',qp}+g^{\mathrm{Ref}}_{rs,r's',pq}\right).
 \end{aligned}
 \label{eq:projected_kernel}
\end{equation}

\filbreak
To evaluate $g^{\mathrm{Ref}}$ in Eq.~\eqref{eq:kref_third}, we recall that $\Kref$ is the spin-flip kernel at zero spin density.\cite{Qin_2026_nttda} The Coulomb term vanishes because a spin-flip perturbation leaves the total charge density unchanged to first order. At zero spin density, spin rotational symmetry makes each of the two transverse spin responses equal to the longitudinal response.\cite{Li_2025_sfgrad} Adding the two transverse contributions and using the expression for the exact-exchange energy in Appendix~\ref{app:aoc}, we obtain
\begin{equation}
 \Kref_{\mu\nu,\lambda\eta}
 =-c_x(\mu\lambda|\nu\eta)
 +\left.2\frac{\partial^2 E^{\mathrm{pure}}(D^0,D^z)}
 {\partial D^z_{\mu\nu}\,\partial D^z_{\lambda\eta}}
 \right|_{D^z=0}.
 \label{eq:fref_second}
\end{equation}
At fixed nuclear coordinates, the two-electron integrals are independent of the density matrix. Substituting Eq.~\eqref{eq:fref_second} into Eq.~\eqref{eq:kref_third} therefore gives
\begin{equation}
 g^{\mathrm{Ref}}_{\mu\nu,\lambda\eta,\kappa\zeta}
 =\left.2\frac{\partial^3 E^{\mathrm{pure}}(D^0,D^z)}
 {\partial D^z_{\mu\nu}\,\partial D^z_{\lambda\eta}\,\partial D^0_{\kappa\zeta}}
 \right|_{D^z=0}.
 \label{eq:kref_third_explicit}
\end{equation}

We now substitute Eqs.~\eqref{eq:projected_fock} and~\eqref{eq:projected_kernel} into Eq.~\eqref{eq:Q_expansion}. By the permutation symmetries of $c$ and $d$ in Eq.~\eqref{eq:coefficient_symmetry}, the two $\delta$ terms in Eq.~\eqref{eq:projected_fock} contribute equally to $Q_{qp}$, as do the four in Eq.~\eqref{eq:projected_kernel}. Combining the terms proportional to $f_p$ using $K^{\mathrm{SAO}}_{rs,pq}=K^{\mathrm{SAO}}_{sr,qp}$ and $g^{\mathrm{Ref}}_{rs,r's',pq}=g^{\mathrm{Ref}}_{sr,s'r',qp}$, we obtain
\begin{equation}
 \begin{aligned}
 Q_{qp}={}&\sum_{MN}X_M X_N\bigg(
 \sum_r c_{MN}^{\Delta S,pr}F^0_{qr}
 +2\sum_{rst}d_{MN}^{\Delta S,prst}\Kref_{qr,st}\\
 &+f_p\sum_{rs}c_{MN}^{\Delta S,rs}K^{\mathrm{SAO}}_{rs,qp}\\
 &+f_p\sum_{rsr's'}d_{MN}^{\Delta S,rsr's'}g^{\mathrm{Ref}}_{rs,r's',qp}\bigg).
 \end{aligned}
 \label{eq:q_explicit}
\end{equation}

\filbreak
\section{Explicit Nuclear Derivatives of the Total Energy}
\label{app:xc}

\subsection{Nuclear derivative of the reference energy}
\label{app:reference_derivative}
Taking the partial derivative of Eq.~\eqref{aoc:ks} with respect to the nuclear coordinate $\xi$, while keeping the MO coefficients and orbital occupations fixed, gives three contributions: the derivative of the nuclear--nuclear repulsion energy, the explicit derivative of the one-electron operator (arising from the electron--nuclear attraction potential), and the contributions arising from the dependence of the AO basis functions on $\xi$. The latter contributions can be combined using the high-spin ROREF Fock matrix in Eq.~\eqref{eq:ro_fock}, yielding
\begin{align}
 \frac{\partial E^{\mathrm{ROREF}}}{\partial\xi}
 &=\frac{\partial E_{\mathrm{NN}}}{\partial\xi}
 +\sum_{\mu\nu}D^0_{\mu\nu}
 \left\langle\chi_\mu\middle|\frac{\partial\hat h}{\partial\xi}\middle|\chi_\nu\right\rangle
 \notag\\
 &\quad+\sum_\sigma\sum_{\mu\nu}D^{\sigma\sigma}_{\mu\nu}
 \left(F^{\mathrm{ROREF},\sigma\sigma}_{\mu^\xi\nu}+F^{\mathrm{ROREF},\sigma\sigma}_{\mu\nu^\xi}\right).
 \label{eq:explicit_reference}
\end{align}
Here a superscript $\xi$ on an AO index denotes differentiation of the corresponding basis function, $\chi_{\mu^\xi}=\partial\chi_\mu/\partial\xi$.

\subsection{Nuclear derivatives of the Fock matrix, reference kernel, and overlap matrix in the AO basis}
\label{app:kernel_deriv}
Both $\bm F^0$ and $\Kref$ in Eqs.~\eqref{eq:fixed_fock} and~\eqref{eq:fixed_kernel} are evaluated at zero spin density. With $\bm D^{\uparrow\uparrow}=\bm D^{\downarrow\downarrow}=\bm D^0/2$, the derivative of the total density at fixed MO coefficients and occupations is
\begin{equation}
 \frac{\partial\rho^0}{\partial\xi}
 =\sum_{\lambda\eta}D^0_{\lambda\eta}
 \left(\chi_{\lambda^\xi}\chi_\eta+\chi_\lambda\chi_{\eta^\xi}\right).
 \label{eq:total_density_derivative}
\end{equation}
Following Li et al.,\cite{Li_2025_sfgrad} we differentiate the spin-averaged Fock matrix and use the definition of $K^{\mathrm{SAO}}$ in Eq.~\eqref{eq:charge_kernel} to obtain
\begin{align}
 \frac{\partial F^0_{\mu\nu}}{\partial\xi}
 &=F^0_{\mu^\xi\nu}+F^0_{\mu\nu^\xi}
 +\left\langle\chi_\mu\middle|\frac{\partial\hat h}{\partial\xi}
 \middle|\chi_\nu\right\rangle \notag\\
 &\quad+\sum_{\lambda\eta}D^0_{\lambda\eta}
 \left(K^{\mathrm{SAO}}_{\mu\nu,\lambda^\xi\eta}+K^{\mathrm{SAO}}_{\mu\nu,\lambda\eta^\xi}\right).
 \label{eq:explicit_fock_ao}
\end{align}
The first two terms arise from changes in the two basis functions, the third from the change in the electron--nuclear attraction potential, and the last from the change in the total density.

Similarly, we differentiate the four basis functions in the reference kernel and use $g^{\mathrm{Ref}}$ defined in Eq.~\eqref{eq:kref_third} to account for the change in density,
\begin{align}
 \frac{\partial\Kref_{\mu\nu,\lambda\eta}}{\partial\xi}
 &=\Kref_{\mu^\xi\nu,\lambda\eta}+\Kref_{\mu\nu^\xi,\lambda\eta}
 +\Kref_{\mu\nu,\lambda^\xi\eta}+\Kref_{\mu\nu,\lambda\eta^\xi}\notag\\
 &\quad+\sum_{\kappa\zeta}D^0_{\kappa\zeta}
 \left(g^{\mathrm{Ref}}_{\mu\nu,\lambda\eta,\kappa^\xi\zeta}
 +g^{\mathrm{Ref}}_{\mu\nu,\lambda\eta,\kappa\zeta^\xi}\right).
 \label{eq:explicit_kernel_ao}
\end{align}
The first four terms arise from the basis functions in the matrix element and the last from the dependence of the reference kernel on the total density.

The derivative of the overlap matrix element $S_{\mu\nu}=\langle\chi_\mu|\chi_\nu\rangle$ arises solely from changes in the two basis functions,
\begin{equation}
 \frac{\partial S_{\mu\nu}}{\partial\xi}
 =\left\langle\chi_{\mu^\xi}\middle|\chi_\nu\right\rangle
 +\left\langle\chi_\mu\middle|\chi_{\nu^\xi}\right\rangle .
 \label{eq:explicit_overlap_ao}
\end{equation}

\bibliography{references}



\section*{Supplementary material}

Supporting Information for

# Analytic Gradients for Noncollinear Tensor TDA


Yu Jing, Yue Yu, Tai Wang, and Yunlong Xiao*

College of Chemistry and Molecular Engineering, Peking University,
Beijing 100871, The People's Republic of China
xiaoyl@pku.edu.cn


## S1. Analytic gradients for odd-electron systems

We tested two doublet states of $N_2^+$ and one doublet state of $CH_2O^+$ in the $\Delta S = 0$ sector using doublet references. For each state, we compared the projection of the analytic gradient onto a unit vector $\boldsymbol{u}$ with the central finite difference of the total energy along the same direction,

$$\boldsymbol{u}^{\mathrm{T}} \nabla E_I(\boldsymbol{R}) \simeq \frac{E_I(\boldsymbol{R} + h\boldsymbol{u}) - E_I(\boldsymbol{R} - h\boldsymbol{u})}{2h}. \tag{S1}$$

We used $h = 2 \times 10^{-4}\, a_0$ and retained the level-5 quadrature grid of the central geometry for both displacements. The absolute errors in all three directional derivatives are below $10^{-7}\, E_{\mathrm{h}}/a_0$ (Table S1).

Table S1. Comparison of analytical and numerical directional derivatives at the B3LYP level ($E_{\mathrm{h}}/a_0$).

| Molecule and state | Basis | Analytic | Numerical | Absolute error |
| --- | --- | ---: | ---: | ---: |
| $N_2^+$, $1\,^2\Sigma_g^+$ | aug-cc-pVTZ | 0.040359251 | 0.040359152 | $9.87 \times 10^{-8}$ |
| $N_2^+$, $2\,^2\Sigma_u^+$ | STO-3G | -0.191083279 | -0.191083225 | $5.42 \times 10^{-8}$ |
| $CH_2O^+$, $1\,^2B_2$ | STO-3G | -0.039965661 | -0.039965619 | $4.27 \times 10^{-8}$ |

For $N_2^+$ we placed the nuclei on the $z$ axis at $z = \pm 0.5582$ and $\pm 0.6310$ Å for the first and second tests, respectively. The displacements have $u_{1z} = -1/\sqrt{2}$ and $u_{2z} = 1/\sqrt{2}$. For $CH_2O^+$, Table S2 lists the Cartesian coordinates (in Å) and the displacement direction vector (dimensionless) used in the test. All $x$ coordinates and $x$ components of the displacement direction are zero.

Table S2. Cartesian coordinates and displacement direction for the $CH_2O^+$ directional-derivative test.

| Atom | $y$ | $z$ | $u_y$ | $u_z$ |
| :---: | ---: | ---: | ---: | ---: |
| C | 0 | 0 | 0 | 0 |
| O | 0 | 1.338000 | 0 | 0.187617 |
| H | 0.964903 | −0.526082 | 0.609227 | 0.333530 |
| H | −0.964903 | −0.526082 | −0.609227 | 0.333530 |

# S2. Optimization of singlet conical intersections

We located the $S_0/S_1$ intersections by minimizing the penalty function $F_\sigma$ in Section 3.3 of the main text, with $d = E_1 - E_0$ and $\alpha = 0.02\,E_{\mathrm{h}}$.

## S2.1. Seven MECIs (Section 3.3.1)

For the seven intersections in Table 5 of the main text, we used the BFGS algorithm with an initial penalty weight of $\sigma = 5$, increasing it to 10, 20, and 40 as needed. All 21 optimizations with the three functionals met both convergence criteria. The energy gap was below $3.6 \times 10^{-4}\,E_{\mathrm{h}}$, and the absolute value of each Cartesian component of the penalty gradient was below $5 \times 10^{-4}\,E_{\mathrm{h}}/a_0$.

## S2.2. Twisted and planar intersections in fulvene (Section 3.3.2)

To resolve energy splittings on the meV scale near the intersection, we tightened the gap tolerance to $10^{-4}\,E_{\mathrm{h}}$ and kept the same gradient threshold. The penalty weight started at 10 and increased to 30, 100, and 300 as needed.

For the twisted MECI, we applied the gradient threshold to each component of $\nabla F_\sigma$. For the planar intersection, we constrained the exocyclic dihedral angle to $|\phi| = 180^\circ$ within $10^{-6}$ rad. In this case, we tested only the components of the gradient tangent to the constraint surface. With $\boldsymbol{j} = \nabla\phi$, the projected gradient is

$$(\nabla F_\sigma)_\parallel = \nabla F_\sigma - \boldsymbol{j}\frac{\boldsymbol{j}^{\mathrm{T}}\nabla F_\sigma}{\boldsymbol{j}^{\mathrm{T}}\boldsymbol{j}}. \tag{S2}$$

All 12 optimizations of the two intersections with the six functionals converged.

# S3. Branching plane at the twisted MECI of fulvene

Following our work on spin-flip TDDFT nonadiabatic couplings,[1] we chose the analytic gradient difference $\boldsymbol{g} = \nabla E_1 - \nabla E_0$ as the first axis and the component of the nonadiabatic coupling vector $\boldsymbol{d}_{01}$ perpendicular to it as the second. The corresponding unit vectors are

$$\boldsymbol{e}_x = \frac{\boldsymbol{g}}{\|\boldsymbol{g}\|}, \qquad \boldsymbol{e}_y = \frac{\boldsymbol{d}_{01} - (\boldsymbol{e}_x^{\mathrm{T}}\boldsymbol{d}_{01})\boldsymbol{e}_x}{\|\boldsymbol{d}_{01} - (\boldsymbol{e}_x^{\mathrm{T}}\boldsymbol{d}_{01})\boldsymbol{e}_x\|}. \tag{S3}$$

We evaluated $\boldsymbol{d}_{01}$ by central finite differences with steps of $10^{-5}$ and $5 \times 10^{-6}\,a_0$, followed by Richardson extrapolation.

With the BH&HLYP/def2-SVP twisted MECI as the origin, we sampled each axis from $-0.025$ to $0.025\,a_0$ in steps of $0.005\,a_0$. We generated a level-3 quadrature grid at each of the 121 geometries and computed both singlet energies to obtain the surfaces in Figure 4 of the main text.

# S4. Verification of minimum-energy crossing points

A minimum-energy crossing point (MECP) of two states $A$ and $B$ of different spin is a local minimum of the mean energy $\bar{E} = (E_A + E_B)/2$ subject to $E_A = E_B$. For the crossings in Tables 8 and 9 of the main text, we first tested for stationarity along the crossing seam and then examined the curvature at each stationary point.

**First-order condition.** At a stationary point, the projection of the mean energy gradient onto the seam vanishes. Since $\boldsymbol{n} = \nabla(E_A - E_B)$ is normal to the seam, the projected gradient is

$$\boldsymbol{G}_{\mathrm{seam}} = \nabla \bar{E} - \lambda \boldsymbol{n}, \qquad \lambda = \frac{\boldsymbol{n}^{\mathrm{T}} \nabla \bar{E}}{\boldsymbol{n}^{\mathrm{T}} \boldsymbol{n}}. \tag{S4}$$

We required $|E_A - E_B| < 10^{-7}\,E_{\mathrm{h}}$ and $\|\boldsymbol{G}_{\mathrm{seam}}\|_2 < 10^{-4}\,E_{\mathrm{h}}/\text{Å}$.

**Second-order condition.** A stationary point is a local minimum on the seam if the Hessian of the Lagrangian $L = \bar{E} - \lambda(E_A - E_B)$ is positive definite in the internal tangent space of the seam. Both molecules have four atoms. Removing three translations, three rotations, and the seam normal from the 12 Cartesian degrees of freedom leaves five independent tangent directions.

In an orthonormal basis $\{\boldsymbol{u}_i\}$ for this space, we evaluated the projected Hessian by central differences of analytic gradients, holding $\lambda$ fixed at its value at the crossing $\boldsymbol{R}$,

$$H_{ij} \simeq \boldsymbol{u}_i^{\mathrm{T}} \frac{\nabla L(\boldsymbol{R} + s\boldsymbol{u}_j) - \nabla L(\boldsymbol{R} - s\boldsymbol{u}_j)}{2s}, \qquad s = 0.002\,\text{Å}. \tag{S5}$$

We regenerated the atom-centered grid at each displaced geometry and diagonalized $(\boldsymbol{H} + \boldsymbol{H}^{\mathrm{T}})/2$. As shown in Table S3, all 12 crossings satisfy both convergence criteria and have a positive smallest eigenvalue $\kappa_1$. They are therefore local minima on the crossing seam.

Table S3. Residual energy gaps ($E_{\mathrm{h}}$), projected gradient norms ($E_{\mathrm{h}}/\text{Å}$), and smallest eigenvalues of the projected Hessian ($E_{\mathrm{h}}/\text{Å}^2$) at the spin crossings (cc-pVTZ, level-4 grid).

| Functional | $\lvert E_A - E_B \rvert$ | $\lVert \boldsymbol{G}_{\mathrm{seam}} \rVert_2$ | $\kappa_1$ |
| --- | --- | --- | --- |
| HCOH, singlet–triplet | | | |
| PBE | $1.27 \times 10^{-11}$ | $3.39 \times 10^{-6}$ | 0.149768 |
| TPSS | $1.14 \times 10^{-10}$ | $5.54 \times 10^{-6}$ | 0.154069 |
| B3LYP | $2.04 \times 10^{-11}$ | $4.18 \times 10^{-6}$ | 0.144419 |
| PBE0 | $2.36 \times 10^{-11}$ | $4.62 \times 10^{-6}$ | 0.156350 |
| BH&HLYP | $3.70 \times 10^{-11}$ | $4.78 \times 10^{-6}$ | 0.150078 |
| CAM-B3LYP | $1.00 \times 10^{-10}$ | $5.20 \times 10^{-6}$ | 0.146716 |
| $CH_2O^+$, doublet–quartet | | | |
| PBE | $1.70 \times 10^{-8}$ | $2.68 \times 10^{-6}$ | 0.121879 |
| TPSS | $2.80 \times 10^{-11}$ | $2.04 \times 10^{-5}$ | 0.145314 |
| B3LYP | $1.52 \times 10^{-11}$ | $3.11 \times 10^{-6}$ | 0.166421 |
| PBE0 | $3.35 \times 10^{-9}$ | $2.10 \times 10^{-5}$ | 0.183095 |
| BH&HLYP | $9.18 \times 10^{-10}$ | $2.93 \times 10^{-6}$ | 0.207269 |
| CAM-B3LYP | $8.69 \times 10^{-11}$ | $1.81 \times 10^{-6}$ | 0.174688 |

# S5. Cartesian coordinates of optimized structures

Tables S4–S11 provide the Cartesian coordinates (in Å) of the optimized geometries reported in Tables 2–9 of the main text, respectively.

Table S4. Optimized geometries of butadiene (Table 2).

$1\,^1A_g$**, PBE0**

| Atom | $x$ | $y$ | $z$ |
|---|---:|---:|---:|
| C | -0.408841638 | -1.800825703 | 0.000000000 |
| C | -0.551493115 | -0.466472907 | 0.000000000 |
| C | 0.551493115 | 0.466472907 | 0.000000000 |
| C | 0.408841638 | 1.800825703 | 0.000000000 |
| H | -1.265211513 | -2.465608289 | 0.000000000 |
| H | 0.575480820 | -2.260704957 | 0.000000000 |
| H | -1.551805807 | -0.035787716 | 0.000000000 |
| H | 1.551805807 | 0.035787716 | 0.000000000 |
| H | 1.265211513 | 2.465608289 | 0.000000000 |
| H | -0.575480820 | 2.260704957 | 0.000000000 |

$1\,^1A_g$**, B3LYP**

| Atom | $x$ | $y$ | $z$ |
|---|---:|---:|---:|
| C | -0.410123388 | -1.806040835 | 0.000000000 |
| C | -0.552145814 | -0.470758387 | 0.000000000 |
| C | 0.552145814 | 0.470758387 | 0.000000000 |
| C | 0.410123388 | 1.806040835 | 0.000000000 |
| H | -1.266421865 | -2.469893384 | 0.000000000 |
| H | 0.571416169 | -2.270202514 | 0.000000000 |
| H | -1.552916986 | -0.042662576 | 0.000000000 |
| H | 1.552916986 | 0.042662576 | 0.000000000 |
| H | 1.266421865 | 2.469893384 | 0.000000000 |
| H | -0.571416169 | 2.270202514 | 0.000000000 |

$2\,^1A_g$**, PBE0**

| Atom | $x$ | $y$ | $z$ |
|---|---:|---:|---:|
| C | 1.829457573 | 0.699027985 | 0.000000000 |
| C | 0.350364396 | 0.601891468 | 0.000000000 |
| C | -0.350364815 | -0.601891882 | 0.000000000 |
| C | -1.829457766 | -0.699027501 | 0.000000000 |
| H | 2.317486158 | 1.663861487 | -0.000000000 |
| H | 2.438931311 | -0.196363238 | 0.000000000 |
| H | -0.212126061 | 1.531987614 | -0.000000000 |
| H | 0.212126471 | -1.531987850 | -0.000000000 |
| H | -2.317485677 | -1.663861116 | -0.000000000 |
| H | -2.438931589 | 0.196363034 | 0.000000000 |

$2\,^1A_g$**, B3LYP**

| Atom | $x$ | $y$ | $z$ |
|---|---:|---:|---:|
| C | 1.837910355 | 0.701156703 | 0.000000000 |
| C | 0.354363080 | 0.601929747 | 0.000000000 |
| C | -0.354361558 | -0.601928546 | 0.000000000 |
| C | -1.837912111 | -0.701157969 | 0.000000000 |
| H | 2.321907075 | 1.666846873 | 0.000000000 |
| H | 2.450600268 | -0.190586956 | -0.000000000 |
| H | -0.204194059 | 1.532294808 | -0.000000000 |
| H | 0.204194197 | -1.532294892 | -0.000000000 |
| H | -2.321907213 | -1.666846914 | -0.000000000 |
| H | -2.450600029 | 0.190587148 | -0.000000000 |

Table S5. Optimized doublet geometries of $N_2^+$ and $CH_2O^+$ ($C_{2v}$) (Table 3).

$N_2^+$**,** $1^2\Sigma_g^+$**, B3LYP**

| Atom | $x$ | $y$ | $z$ |
|---|---:|---:|---:|
| N | 0.000000000 | 0.000000000 | -0.552696121 |
| N | 0.000000000 | 0.000000000 | 0.552696121 |

$N_2^+$**,** $2^2\Sigma_u^+$**, B3LYP**

| Atom | $x$ | $y$ | $z$ |
|---|---:|---:|---:|
| N | 0.000000000 | 0.000000000 | -0.628205684 |
| N | 0.000000000 | 0.000000000 | 0.628205684 |

$CH_2O^+$**,** $1^2A_1$**, B3LYP**

| Atom | $x$ | $y$ | $z$ |
|---|---:|---:|---:|
| C | 0.000000000 | 0.000000000 | 0.000000000 |
| O | 0.000000000 | 0.000000000 | 1.275301017 |
| H | 0.000000000 | 1.015743856 | -0.442546196 |
| H | 0.000000000 | -1.015743856 | -0.442546196 |

$CH_2O^+$**,** $1^2B_1$**, B3LYP**

| Atom | $x$ | $y$ | $z$ |
|---|---:|---:|---:|
| C | 0.000000000 | 0.000000000 | 0.000000000 |
| O | 0.000000000 | 0.000000000 | 1.186493500 |
| H | 0.000000000 | 0.966691513 | -0.565821681 |
| H | 0.000000000 | -0.966691513 | -0.565821681 |

$CH_2O^+$**,** $1^2B_2$**, B3LYP**

| Atom | $x$ | $y$ | $z$ |
|---|---:|---:|---:|
| C | 0.000000000 | 0.000000000 | 0.000000000 |
| O | 0.000000000 | 0.000000000 | 1.342557928 |
| H | 0.000000000 | 0.965134114 | -0.519553022 |
| H | 0.000000000 | -0.965134114 | -0.519553022 |

$CH_2O^+$**,** $2^2B_2$**, B3LYP**

| Atom | $x$ | $y$ | $z$ |
|---|---:|---:|---:|
| C | 0.000000000 | 0.000000000 | 0.000000000 |
| O | 0.000000000 | 0.000000000 | 1.208373161 |
| H | 0.000000000 | 0.799395301 | -0.837429239 |
| H | 0.000000000 | -0.799395301 | -0.837429239 |

Table S6. Doublet and quartet minima of $N_2^+$ (Table 4).

$N_2^+$**, doublet, B3LYP**

| Atom | $x$ | $y$ | $z$ |
|---|---:|---:|---:|
| N | -0.000000000 | -0.000000000 | -0.552694860 |
| N | 0.000000000 | -0.000000000 | 0.552694860 |

$N_2^+$**, doublet, BH&HLYP**

| Atom | $x$ | $y$ | $z$ |
|---|---:|---:|---:|
| N | 0.000000000 | 0.000000000 | -0.546932580 |
| N | -0.000000000 | -0.000000000 | 0.546932580 |

$N_2^+$**, doublet, BLYP**

| Atom | $x$ | $y$ | $z$ |
|---|---:|---:|---:|
| N | -0.000000000 | 0.000000000 | -0.558162945 |
| N | -0.000000000 | -0.000000000 | 0.558162945 |

$N_2^+$**, doublet, CAM-B3LYP**

| Atom | $x$ | $y$ | $z$ |
|---|---:|---:|---:|
| N | -0.000000000 | 0.000000000 | -0.550746502 |
| N | -0.000000000 | -0.000000000 | 0.550746502 |

$N_2^+$**, doublet, PBE**

| Atom | $x$ | $y$ | $z$ |
|---|---:|---:|---:|
| N | -0.000000000 | 0.000000000 | -0.557616374 |
| N | 0.000000000 | -0.000000000 | 0.557616374 |

$N_2^+$**, doublet, PBE0**

| Atom | $x$ | $y$ | $z$ |
|---|---:|---:|---:|
| N | -0.000000000 | 0.000000000 | -0.551777597 |
| N | 0.000000000 | -0.000000000 | 0.551777597 |

$N_2^+$**, doublet, TPSS**

| Atom | $x$ | $y$ | $z$ |
|---|---:|---:|---:|
| N | 0.000000000 | 0.000000000 | -0.556932817 |
| N | 0.000000000 | -0.000000000 | 0.556932817 |

$N_2^+$**, quartet, B3LYP**

| Atom | $x$ | $y$ | $z$ |
|---|---:|---:|---:|
| N | 0.000000000 | 0.000000000 | -0.658191975 |
| N | 0.000000000 | 0.000000000 | 0.658191975 |

$N_2^+$**, quartet, BH&HLYP**

| Atom | $x$ | $y$ | $z$ |
|---|---:|---:|---:|
| N | 0.000000000 | 0.000000000 | -0.648778651 |
| N | 0.000000000 | 0.000000000 | 0.648778651 |

$N_2^+$**, quartet, BLYP**

| Atom | $x$ | $y$ | $z$ |
|---|---:|---:|---:|
| N | 0.000000000 | 0.000000000 | -0.667609523 |
| N | 0.000000000 | 0.000000000 | 0.667609523 |

$N_2^+$**, quartet, CAM-B3LYP**

| Atom | $x$ | $y$ | $z$ |
|---|---:|---:|---:|
| N | 0.000000000 | 0.000000000 | -0.653999612 |
| N | 0.000000000 | 0.000000000 | 0.653999612 |

$N_2^+$**, quartet, PBE**

| Atom | $x$ | $y$ | $z$ |
|---|---:|---:|---:|
| N | 0.000000000 | 0.000000000 | -0.662051708 |
| N | 0.000000000 | 0.000000000 | 0.662051708 |

$N_2^+$**, quartet, PBE0**

| Atom | $x$ | $y$ | $z$ |
|---|---:|---:|---:|
| N | 0.000000000 | 0.000000000 | -0.652820464 |
| N | 0.000000000 | 0.000000000 | 0.652820464 |

$N_2^+$**, quartet, TPSS**

| Atom | $x$ | $y$ | $z$ |
|---|---:|---:|---:|
| N | 0.000000000 | 0.000000000 | -0.664308274 |
| N | 0.000000000 | 0.000000000 | 0.664308274 |

Table S7. Franck–Condon geometries and singlet intersections (Table 5). PSB3 and ethylene minima.

**PSB3, B3LYP**

| Atom | $x$ | $y$ | $z$ |
|---|---|---|---|
| C | -0.020345195 | -0.031283276 | 0.000017869 |
| C | 1.126456151 | 0.693147739 | -0.000032737 |
| C | 2.421086342 | 0.071152355 | 0.000014851 |
| C | 3.605005902 | 0.759390990 | 0.000028666 |
| C | 4.836891270 | 0.064780522 | 0.000015550 |
| N | 6.016228242 | 0.643130270 | -0.000007201 |
| H | -0.008943988 | -1.118434229 | -0.000042572 |
| H | 1.082196450 | 1.780141517 | -0.000011105 |
| H | 2.446180878 | -1.018845963 | 0.000014160 |
| H | 3.610516859 | 1.847488884 | -0.000014478 |
| H | 4.841992970 | -1.023295600 | -0.000011746 |
| H | 6.118067614 | 1.653412246 | 0.000010396 |
| H | -0.991971827 | 0.452033987 | 0.000052018 |
| H | 6.871538406 | 0.098854459 | -0.000031256 |

**PSB3, BH&HLYP**

| Atom | $x$ | $y$ | $z$ |
|---|---|---|---|
| C | 0.006029843 | -0.034140880 | 0.000002963 |
| C | 1.142289584 | 0.693618415 | -0.000029282 |
| C | 2.424614633 | 0.081668698 | -0.000021059 |
| C | 3.604911542 | 0.766897056 | -0.000018264 |
| C | 4.819540325 | 0.069737155 | 0.000027054 |
| N | 5.992804991 | 0.631733391 | 0.000012966 |
| H | 0.025216570 | -1.112578632 | -0.000003438 |
| H | 1.092663405 | 1.771732862 | -0.000035738 |
| H | 2.453355814 | -0.999861425 | 0.000045313 |
| H | 3.613514063 | 1.846351321 | -0.000034225 |
| H | 4.813636849 | -1.010302890 | 0.000050771 |
| H | 6.101055514 | 1.632363997 | 0.000005088 |
| H | -0.960632906 | 0.439799904 | 0.000032572 |
| H | 6.835293206 | 0.083900093 | -0.000037889 |

**PSB3, TPSS**

| Atom | $x$ | $y$ | $z$ |
|---|---|---|---|
| C | -0.024265208 | -0.031741909 | 0.000000000 |
| C | 1.129806814 | 0.694282574 | 0.000000000 |
| C | 2.428827182 | 0.068537170 | 0.000000000 |
| C | 3.612452489 | 0.763724367 | 0.000000000 |
| C | 4.853575197 | 0.069768207 | 0.000000000 |
| N | 6.034351556 | 0.658390091 | 0.000000000 |
| H | -0.013590145 | -1.121156371 | 0.000000000 |
| H | 1.086735456 | 1.783574964 | 0.000000000 |
| H | 2.456013538 | -1.023506065 | 0.000000000 |
| H | 3.615013467 | 1.854085445 | 0.000000000 |
| H | 4.866833146 | -1.019611743 | 0.000000000 |
| H | 6.131394122 | 1.672612449 | 0.000000000 |
| H | -0.996762097 | 0.454809037 | 0.000000000 |
| H | 6.896168293 | 0.117753092 | 0.000000000 |

**Ethylene, B3LYP**

| Atom | $x$ | $y$ | $z$ |
|---|---|---|---|
| C | -0.009734705 | 0.000000000 | 0.000000005 |
| C | 1.329734705 | 0.000000000 | -0.000000005 |
| H | -0.581152725 | 0.925151246 | -0.000000001 |
| H | -0.581152725 | -0.925151246 | -0.000000001 |
| H | 1.901152725 | 0.925151246 | 0.000000001 |
| H | 1.901152725 | -0.925151246 | 0.000000001 |

**Ethylene, BH&HLYP**

| Atom | $x$ | $y$ | $z$ |
|---|---|---|---|
| C | -0.008863646 | -0.000000000 | -0.000000000 |
| C | 1.328863646 | 0.000000000 | 0.000000001 |
| H | -0.572755073 | 0.919122238 | 0.000000000 |
| H | -0.572755073 | -0.919122238 | 0.000000000 |
| H | 1.892755073 | 0.919122238 | -0.000000000 |
| H | 1.892755073 | -0.919122238 | -0.000000000 |

**Ethylene, TPSS**

| Atom | $x$ | $y$ | $z$ |
|---|---|---|---|
| C | -0.012389452 | -0.000000000 | 0.000000004 |
| C | 1.332389452 | -0.000000000 | -0.000000003 |
| H | -0.585607841 | 0.927102288 | -0.000000001 |
| H | -0.585607841 | -0.927102288 | -0.000000001 |
| H | 1.905607841 | 0.927102288 | 0.000000001 |
| H | 1.905607841 | -0.927102288 | 0.000000001 |

**Table S7 (continued).** Methyliminium and styrene minima (Table 5).

**Methyliminium, B3LYP**

| Atom | $x$ | $y$ | $z$ |
|---|---|---|---|
| C | 0.018569936 | 0.000000000 | 0.000000001 |
| N | 1.304582806 | 0.000000000 | -0.000000001 |
| H | -0.523057076 | 0.943778237 | 0.000010987 |
| H | -0.523057076 | -0.943778237 | -0.000010987 |
| H | 1.840712874 | 0.866623355 | -0.000009455 |
| H | 1.840712874 | -0.866623355 | 0.000009456 |

**Methyliminium, BH&HLYP**

| Atom | $x$ | $y$ | $z$ |
|---|---|---|---|
| C | 0.023525417 | 0.000000000 | -0.000000015 |
| N | 1.298153884 | 0.000000000 | 0.000000017 |
| H | -0.510392254 | 0.937710587 | -0.000000084 |
| H | -0.510392254 | -0.937710587 | 0.000000092 |
| H | 1.829134487 | 0.861300909 | 0.000000100 |
| H | 1.829134487 | -0.861300909 | -0.000000110 |

**Methyliminium, TPSS**

| Atom | $x$ | $y$ | $z$ |
|---|---|---|---|
| C | 0.014180786 | -0.000000000 | -0.000000020 |
| N | 1.308133378 | 0.000000000 | 0.000000009 |
| H | -0.525979030 | 0.946045078 | 0.000000352 |
| H | -0.525979030 | -0.946045078 | -0.000000339 |
| H | 1.845938252 | 0.868654260 | -0.000000377 |
| H | 1.845938252 | -0.868654260 | 0.000000375 |

**Styrene, B3LYP**

| Atom | $x$ | $y$ | $z$ |
|---|---|---|---|
| C | 1.379400341 | 0.065703868 | -0.000018043 |
| C | 0.608147944 | 1.246835112 | -0.000006807 |
| C | -0.783700401 | 1.193876616 | 0.000024677 |
| C | -1.446975776 | -0.040632971 | -0.000019081 |
| C | -0.699017096 | -1.221068748 | -0.000004552 |
| C | 0.695565406 | -1.166685380 | 0.000022570 |
| C | 2.848869111 | 0.064448192 | 0.000007913 |
| C | 3.674864539 | 1.129861967 | -0.000000076 |
| H | 1.101206714 | 2.214307660 | 0.000001758 |
| H | -1.356262742 | 2.117392283 | -0.000006763 |
| H | -2.532572694 | -0.078763654 | 0.000005240 |
| H | -1.201096804 | -2.184704974 | 0.000001592 |
| H | 1.270034848 | -2.090044735 | -0.000006480 |
| H | 3.300575385 | -0.927492990 | -0.000001124 |
| H | 3.315091368 | 2.154912836 | 0.000000293 |
| H | 4.751855997 | 0.995347119 | -0.000001130 |

**Styrene, BH&HLYP**

| Atom | $x$ | $y$ | $z$ |
|---|---|---|---|
| C | 1.377230904 | 0.065140613 | -0.000008515 |
| C | 0.609988405 | 1.239512608 | 0.000016023 |
| C | -0.770200678 | 1.188052596 | 0.000038229 |
| C | -1.430851776 | -0.038379667 | -0.000007727 |
| C | -0.687116665 | -1.211030228 | -0.000028651 |
| C | 0.696229433 | -1.159679450 | 0.000000230 |
| C | 2.836788622 | 0.065221426 | -0.000028317 |
| C | 3.655792789 | 1.125394211 | 0.000032953 |
| H | 1.099465431 | 2.199312316 | -0.000008286 |
| H | -1.337580753 | 2.104869414 | -0.000018165 |
| H | -2.507888574 | -0.076164063 | 0.000001790 |
| H | -1.186460614 | -2.166656811 | 0.000012756 |
| H | 1.264628343 | -2.076725768 | 0.000006544 |
| H | 3.287717356 | -0.917538225 | 0.000009578 |
| H | 3.296023370 | 2.141338172 | -0.000008476 |
| H | 4.724463210 | 0.992311726 | -0.000009961 |

**Styrene, TPSS**

| Atom | $x$ | $y$ | $z$ |
|---|---|---|---|
| C | 1.468317736 | 0.149602656 | -0.000052097 |
| C | 0.634299892 | 1.293193459 | -0.000020132 |
| C | -0.758033449 | 1.166779292 | -0.000018087 |
| C | -1.357446558 | -0.105110840 | -0.000025576 |
| C | -0.546373823 | -1.249528060 | -0.000029435 |
| C | 0.848259242 | -1.121417776 | -0.000029892 |
| C | 2.937866019 | 0.223065215 | -0.000029483 |
| C | 3.709963192 | 1.336407777 | -0.000013273 |
| H | 1.078101961 | 2.287484750 | 0.000062080 |
| H | -1.379868124 | 2.061014325 | 0.000053840 |
| H | -2.442206808 | -0.200030897 | -0.000008128 |
| H | -0.998740012 | -2.240270067 | 0.000019301 |
| H | 1.473230938 | -2.014904717 | 0.000057463 |
| H | 3.441621181 | -0.746616551 | 0.000015794 |
| H | 3.294428396 | 2.343076462 | -0.000008587 |
| H | 4.795161068 | 1.259732698 | 0.000025441 |

**Table S7 (continued).** Ethylene and methyliminium intersections (Table 5).

**Ethylene, ethylidene, B3LYP**

| Atom | $x$ | $y$ | $z$ |
|---|---|---|---|
| C | 0.018691975 | -0.086269742 | -0.001776066 |
| C | 1.456759875 | 0.016247587 | 0.000574404 |
| H | 1.859540208 | -1.021471027 | 0.000846844 |
| H | 1.884597449 | 0.510128278 | -0.888408694 |
| H | -0.895818015 | -0.652266936 | -0.003451529 |
| H | 1.881732267 | 0.509484419 | 0.891287391 |

**Ethylene, ethylidene, BH&HLYP**

| Atom | $x$ | $y$ | $z$ |
|---|---|---|---|
| C | 0.024169719 | -0.092083821 | -0.001769388 |
| C | 1.460374990 | 0.011812891 | 0.000578919 |
| H | 1.861996557 | -1.015141095 | 0.000853496 |
| H | 1.875645632 | 0.506909508 | -0.881176868 |
| H | -0.889446446 | -0.641976506 | -0.003438035 |
| H | 1.872804327 | 0.506270708 | 0.884024968 |

**Ethylene, ethylidene, TPSS**

| Atom | $x$ | $y$ | $z$ |
|---|---|---|---|
| C | 0.009860848 | -0.060699709 | -0.001831371 |
| C | 1.458332737 | 0.024974399 | 0.000570002 |
| H | 1.831132105 | -1.027083867 | 0.000795202 |
| H | 1.893810361 | 0.510622488 | -0.891875331 |
| H | -0.882002244 | -0.678066067 | -0.003517942 |
| H | 1.890901464 | 0.509970307 | 0.894783557 |

**Methyliminium, methylimine, B3LYP**

| Atom | $x$ | $y$ | $z$ |
|---|---|---|---|
| N | 0.006828203 | -0.050406234 | 0.013981995 |
| C | 1.351842210 | 0.028482918 | 0.008632219 |
| H | 1.765799046 | -1.026485927 | -0.002929700 |
| H | 1.745201794 | 0.543033049 | 0.914240775 |
| H | 1.736953331 | 0.559740728 | -0.890866176 |
| H | -0.854358196 | -0.612735011 | 0.012580059 |

**Methyliminium, methylimine, BH&HLYP**

| Atom | $x$ | $y$ | $z$ |
|---|---|---|---|
| N | 0.011843189 | -0.052043830 | 0.013914556 |
| C | 1.362416840 | 0.024672859 | 0.008537918 |
| H | 1.757362585 | -1.019736858 | -0.002873589 |
| H | 1.736387492 | 0.540198374 | 0.905644276 |
| H | 1.728328553 | 0.556719771 | -0.882227488 |
| H | -0.844050046 | -0.608218044 | 0.012627546 |

**Methyliminium, methylimine, TPSS**

| Atom | $x$ | $y$ | $z$ |
|---|---|---|---|
| N | -0.001462674 | -0.029963506 | 0.014210348 |
| C | 1.353891120 | 0.033528808 | 0.008676119 |
| H | 1.745992855 | -1.030978568 | -0.002924746 |
| H | 1.750833892 | 0.543356676 | 0.916132990 |
| H | 1.742656042 | 0.560080803 | -0.892753532 |
| H | -0.841066166 | -0.633327845 | 0.012410241 |

**Ethylene, twisted, B3LYP**

| Atom | $x$ | $y$ | $z$ |
|---|---|---|---|
| C | -0.000874110 | 0.052253149 | -0.154831900 |
| C | 1.408821903 | 0.015476058 | -0.031427500 |
| H | 2.019368574 | -0.896257396 | 0.022547765 |
| H | -0.162847916 | -0.718908125 | -0.964563353 |
| H | -0.326489989 | -0.724195874 | 0.594617640 |
| H | 2.000091989 | 0.933782862 | 0.013278953 |

**Ethylene, twisted, BH&HLYP**

| Atom | $x$ | $y$ | $z$ |
|---|---|---|---|
| C | -0.013261669 | 0.030600887 | 0.013176719 |
| C | 1.384172773 | 0.001735562 | -0.001617649 |
| H | 2.003252235 | -0.898633836 | 0.001165883 |
| H | 0.145805365 | -0.628539661 | -0.921663390 |
| H | -0.536682735 | -0.749539423 | 0.570369984 |
| H | 1.955431241 | 0.906522619 | -0.181021764 |

**Ethylene, twisted, TPSS**

| Atom | $x$ | $y$ | $z$ |
|---|---|---|---|
| C | -0.010368185 | 0.052930759 | -0.171238963 |
| C | 1.415318532 | 0.016416418 | -0.029510176 |
| H | 2.020699695 | -0.897759288 | 0.042799400 |
| H | -0.160934624 | -0.728973834 | -0.977146608 |
| H | -0.330414292 | -0.710425393 | 0.600524508 |
| H | 2.001502105 | 0.939784596 | 0.012748875 |

**Methyliminium, twisted, B3LYP**

| Atom | $x$ | $y$ | $z$ |
|---|---|---|---|
| N | -0.011143488 | 0.000795692 | -0.002068953 |
| C | 1.388751151 | 0.009381599 | -0.002947829 |
| H | 1.865669092 | -0.984259946 | 0.004634556 |
| H | -0.542596092 | 0.289592488 | -0.841720269 |
| H | -0.583333901 | -0.286661246 | 0.814928983 |
| H | 1.855130029 | 0.788987120 | 0.621179904 |

**Methyliminium, twisted, BH&HLYP**

| Atom | $x$ | $y$ | $z$ |
|---|---|---|---|
| N | -0.012264401 | -0.011034630 | 0.032023561 |
| C | 1.323699318 | -0.048026044 | 0.161018631 |
| H | 1.883949876 | -0.948329314 | -0.088738317 |
| H | -0.465881779 | 0.284334963 | -0.826608154 |
| H | -0.630665024 | -0.278313504 | 0.791242977 |
| H | 1.873583334 | 0.819160255 | 0.524915513 |

**Methyliminium, twisted, TPSS**

| Atom | $x$ | $y$ | $z$ |
|---|---|---|---|
| N | -0.013788330 | -0.000222957 | 0.000967273 |
| C | 1.387508306 | 0.004397536 | 0.011348559 |
| H | 1.872400369 | -0.986878382 | -0.005606015 |
| H | -0.543823706 | 0.289451852 | -0.842280813 |
| H | -0.591247301 | -0.286914446 | 0.817043915 |
| H | 1.862022728 | 0.797919809 | 0.614034476 |

**Table S7 (continued).** PSB3 intersections (Table 5).

**PSB3, twisted, B3LYP**

| Atom | $x$ | $y$ | $z$ |
|---|---:|---:|---:|
| C | -0.034880116 | 0.019398947 | 0.206017412 |
| C | 1.294883094 | 0.035294941 | -0.098585654 |
| C | 2.130304410 | -1.127767156 | -0.288824503 |
| C | 3.548335764 | -1.086612024 | -0.007493204 |
| C | 4.531371921 | -1.252034773 | -1.082733923 |
| N | 5.801266842 | -1.102360092 | -0.862870423 |
| H | 3.983188953 | -0.967333496 | 1.000518984 |
| H | 1.739792031 | -2.024957635 | 0.228487440 |
| H | 4.192728759 | -1.477767539 | -2.092864131 |
| H | 1.749698549 | 1.004635743 | -0.307193198 |
| H | 6.491420897 | -1.183768364 | -1.612270194 |
| H | 6.164929049 | -0.891632454 | 0.069771472 |
| H | -0.615658396 | 0.933918353 | 0.173061634 |
| H | -0.562475482 | -0.902342200 | 0.432107249 |

**PSB3, twisted, TPSS**

| Atom | $x$ | $y$ | $z$ |
|---|---:|---:|---:|
| C | -0.032190797 | 0.017021029 | 0.221774068 |
| C | 1.289771574 | 0.038285028 | -0.101753996 |
| C | 2.137351272 | -1.144161974 | -0.333720946 |
| C | 3.535259070 | -1.099786026 | -0.007079894 |
| C | 4.536061772 | -1.254330348 | -1.081277419 |
| N | 5.810640637 | -1.097980008 | -0.863275426 |
| H | 3.956717871 | -0.970738569 | 1.007471876 |
| H | 1.723147464 | -1.999033625 | 0.244353291 |
| H | 4.202423921 | -1.476983908 | -2.095049787 |
| H | 1.760046187 | 1.001667423 | -0.308467632 |
| H | 6.500913699 | -1.178014590 | -1.617383597 |
| H | 6.177288057 | -0.889129097 | 0.072124537 |
| H | -0.616383238 | 0.932511652 | 0.168638417 |
| H | -0.565221447 | -0.902337828 | 0.454118308 |

**PSB3, twisted, BH&HLYP**

| Atom | $x$ | $y$ | $z$ |
|---|---:|---:|---:|
| C | -0.003287261 | -0.026879494 | -0.010342690 |
| C | 1.372384339 | 0.022689272 | 0.003609938 |
| C | 2.178179896 | -1.097894997 | 0.127983108 |
| C | 3.635869143 | -1.041507580 | 0.168261825 |
| C | 4.423955527 | -1.162803893 | -0.979498775 |
| N | 5.733722380 | -1.120607918 | -0.959442567 |
| H | 4.142740216 | -0.918653810 | 1.121079244 |
| H | 1.727268078 | -2.075143940 | 0.255700808 |
| H | 3.959226436 | -1.294633708 | -1.944760408 |
| H | 1.847908176 | 0.988619555 | -0.088965248 |
| H | 6.270462657 | -1.208186386 | -1.806974657 |
| H | 6.251727038 | -1.000671131 | -0.102749336 |
| H | -0.586520206 | 0.871041561 | -0.113334120 |
| H | -0.533037826 | -0.961140706 | 0.080812792 |

**Table S7 (continued).** Styrene intersections (Table 5).

**Styrene, CI1, B3LYP**

| Atom | $x$ | $y$ | $z$ |
|---|---|---|---|
| C | -0.020308426 | 0.009950477 | 0.102683611 |
| C | 1.400084005 | -0.004366345 | 0.046213800 |
| C | 2.118360915 | -1.231623477 | 0.040184437 |
| C | 3.505561436 | -1.226244899 | 0.005619147 |
| C | 4.203703432 | -0.007460373 | -0.008220767 |
| C | 3.513737600 | 1.216404655 | -0.011078312 |
| C | 2.126921038 | 1.219623439 | 0.007740397 |
| C | -0.861427329 | -1.163539342 | 0.175225059 |
| H | -1.598175780 | -1.015682558 | -0.643846105 |
| H | -0.430603746 | 1.033582085 | 0.084697613 |
| H | 1.536335956 | -2.145129301 | 0.064556615 |
| H | 4.055906625 | -2.162103640 | -0.009200747 |
| H | 5.290481599 | -0.009018288 | -0.018267545 |
| H | 4.066461121 | 2.150814887 | -0.029460723 |
| H | 1.577352057 | 2.157557041 | -0.002884825 |
| H | -1.542861731 | -0.965898077 | 1.030628194 |

**Styrene, CI1, BH&HLYP**

| Atom | $x$ | $y$ | $z$ |
|---|---|---|---|
| C | -0.018852781 | -0.035465715 | 0.108178286 |
| C | 1.416735663 | -0.027870378 | 0.053752560 |
| C | 2.128684794 | -1.235835468 | 0.046497284 |
| C | 3.509198112 | -1.218303382 | 0.010411578 |
| C | 4.184881268 | -0.002236903 | -0.020813239 |
| C | 3.491438958 | 1.204913873 | -0.016155448 |
| C | 2.112087795 | 1.190994878 | 0.020658098 |
| C | -0.816676507 | -1.192190325 | 0.154924836 |
| H | -1.584859756 | -0.896028923 | -0.603819820 |
| H | -0.416489029 | 0.987180643 | 0.107891403 |
| H | 1.554798291 | -2.145337848 | 0.071815207 |
| H | 4.063946068 | -2.141849567 | 0.010402350 |
| H | 5.262497106 | 0.006861519 | -0.046434124 |
| H | 4.028755468 | 2.137971166 | -0.037295186 |
| H | 1.555478360 | 2.115370471 | 0.027676593 |
| H | -1.544132932 | -0.882781986 | 0.946099411 |

**Styrene, CI1, TPSS**

| Atom | $x$ | $y$ | $z$ |
|---|---|---|---|
| C | -0.019163077 | 0.029361650 | 0.100167879 |
| C | 1.394235065 | 0.007657613 | 0.048138225 |
| C | 2.113655129 | -1.231493010 | 0.045185870 |
| C | 3.502983891 | -1.231095393 | 0.013950279 |
| C | 4.211027262 | -0.009178094 | -0.013795634 |
| C | 3.524709940 | 1.223926736 | -0.016930145 |
| C | 2.134761581 | 1.236440468 | 0.010665643 |
| C | -0.873104233 | -1.164699704 | 0.160526894 |
| H | -1.602492260 | -1.054502342 | -0.669879269 |
| H | -0.442070381 | 1.049620920 | 0.098109611 |
| H | 1.526423831 | -2.145759263 | 0.070134992 |
| H | 4.050106426 | -2.171833636 | 0.012320490 |
| H | 5.299739263 | -0.018039519 | -0.034804019 |
| H | 4.086455683 | 2.155771409 | -0.041032579 |
| H | 1.587192092 | 2.179165366 | 0.006691777 |
| H | -1.530277499 | -1.012792187 | 1.043558324 |

**Styrene, CI2, B3LYP**

| Atom | $x$ | $y$ | $z$ |
|---|---|---|---|
| C | -0.056779546 | 0.095412548 | 0.103994415 |
| C | 1.386575287 | -0.001872214 | -0.018395780 |
| C | 2.035082951 | -1.266119695 | 0.008284086 |
| C | 3.425947499 | -1.359208167 | 0.004883786 |
| C | 4.224755462 | -0.211345563 | -0.033897873 |
| C | 3.599510358 | 1.042449735 | -0.081348435 |
| C | 2.212951112 | 1.150181262 | -0.071820236 |
| C | -1.062416034 | -0.604693949 | -0.577086389 |
| H | -1.040156499 | -0.815281703 | -1.658933080 |
| H | -0.345824999 | 0.887901744 | -0.702552060 |
| H | 1.437324040 | -2.171618736 | 0.051112854 |
| H | 3.890689245 | -2.341804266 | 0.031520640 |
| H | 5.307396165 | -0.290378930 | -0.027117689 |
| H | 4.201128075 | 1.946872967 | -0.122140609 |
| H | 1.751507186 | 2.134093101 | -0.092321947 |
| H | -2.018026842 | -0.842780441 | -0.100616252 |

**Styrene, CI2, BH&HLYP**

| Atom | $x$ | $y$ | $z$ |
|---|---|---|---|
| C | -0.042590530 | 0.094832269 | 0.099427915 |
| C | 1.401425221 | -0.001742857 | 0.005250884 |
| C | 2.037764831 | -1.254591596 | 0.018653997 |
| C | 3.420409586 | -1.347737758 | -0.002589658 |
| C | 4.210906778 | -0.208354850 | -0.051828098 |
| C | 3.591538553 | 1.036554504 | -0.073625604 |
| C | 2.214058979 | 1.142273319 | -0.038479206 |
| C | -1.052482247 | -0.584826892 | -0.569129277 |
| H | -1.003622218 | -0.859286084 | -1.627626691 |
| H | -0.352886880 | 0.789939949 | -0.785775865 |
| H | 1.442860222 | -2.152109628 | 0.061325409 |
| H | 3.882856567 | -2.322079799 | 0.013036313 |
| H | 5.285215141 | -0.286478638 | -0.068693460 |
| H | 4.187179402 | 1.934628982 | -0.115018317 |
| H | 1.753797652 | 2.117240187 | -0.032216816 |
| H | -2.026328063 | -0.746521870 | -0.118422588 |

**Styrene, CI2, TPSS**

| Atom | $x$ | $y$ | $z$ |
|---|---|---|---|
| C | -0.060172435 | 0.092884384 | 0.112209178 |
| C | 1.379474044 | -0.001182230 | -0.024145541 |
| C | 2.033401537 | -1.272777854 | 0.020233025 |
| C | 3.426815157 | -1.365329211 | 0.011766414 |
| C | 4.230703755 | -0.213548226 | -0.045555628 |
| C | 3.603833071 | 1.046278887 | -0.089095161 |
| C | 2.213837834 | 1.155746349 | -0.076599117 |
| C | -1.065104437 | -0.612172802 | -0.593644143 |
| H | -1.039458890 | -0.787462428 | -1.681577085 |
| H | -0.344633958 | 0.919972934 | -0.661072778 |
| H | 1.431661262 | -2.178334423 | 0.077794504 |
| H | 3.890476071 | -2.350895673 | 0.048948897 |
| H | 5.315256982 | -0.293438775 | -0.050034295 |
| H | 4.206218465 | 1.953727711 | -0.125833496 |
| H | 1.749088684 | 2.141202235 | -0.090676012 |
| H | -2.015826586 | -0.877313191 | -0.118501144 |

Table S8. Fulvene intersections (Table 6).

**Planar CI, B3LYP**

| Atom | $x$ | $y$ | $z$ |
|---|---|---|---|
| C | -2.905253581 | 3.671257269 | -0.028922181 |
| C | -3.807286935 | 2.644231851 | -0.014385724 |
| C | -3.099360206 | 1.261039657 | -0.022544071 |
| C | -1.812872085 | 1.514073070 | -0.041552319 |
| C | -1.681443879 | 3.062361292 | -0.045784554 |
| C | -3.213701186 | 5.238753057 | -0.026993591 |
| H | -4.248797955 | 5.577739359 | -0.012221374 |
| H | -2.384281830 | 5.944754550 | -0.039981952 |
| H | -4.897312680 | 2.752590006 | 0.001134425 |
| H | -3.618450341 | 0.303356617 | -0.013559149 |
| H | -0.969837507 | 0.824253029 | -0.052725149 |
| H | -0.713611570 | 3.575421126 | -0.060654462 |

**Planar CI, BH&HLYP**

| Atom | $x$ | $y$ | $z$ |
|---|---|---|---|
| C | -2.902504904 | 3.657313850 | -0.028989373 |
| C | -3.810168294 | 2.640548696 | -0.014355740 |
| C | -3.106798349 | 1.297838833 | -0.022490486 |
| C | -1.820033418 | 1.550892499 | -0.041503375 |
| C | -1.677421004 | 3.059974534 | -0.045836688 |
| C | -3.205701761 | 5.198337066 | -0.026988819 |
| H | -4.231091876 | 5.543516327 | -0.012496353 |
| H | -2.387609150 | 5.906387449 | -0.039858410 |
| H | -4.890338023 | 2.751254239 | 0.001043665 |
| H | -3.607048292 | 0.339002246 | -0.013780122 |
| H | -0.993995336 | 0.852869328 | -0.052420005 |
| H | -0.719580353 | 3.571430466 | -0.060514936 |

**Planar CI, CAM-B3LYP**

| Atom | $x$ | $y$ | $z$ |
|---|---|---|---|
| C | -2.903656905 | 3.663194294 | -0.028973205 |
| C | -3.809581548 | 2.642552102 | -0.014366024 |
| C | -3.104564873 | 1.283703836 | -0.022499431 |
| C | -1.816748025 | 1.536957739 | -0.041529435 |
| C | -1.678712919 | 3.061600400 | -0.045818881 |
| C | -3.208195523 | 5.211002483 | -0.026970930 |
| H | -4.241048645 | 5.556159076 | -0.012377920 |
| H | -2.383200498 | 5.921873431 | -0.039937012 |
| H | -4.897977434 | 2.754289452 | 0.001139290 |
| H | -3.613866530 | 0.321591605 | -0.013647858 |
| H | -0.981096976 | 0.839324240 | -0.052592027 |
| H | -0.713643301 | 3.577114911 | -0.060617461 |

**Twisted MECI, B3LYP**

| Atom | $x$ | $y$ | $z$ |
|---|---|---|---|
| C | -2.891125687 | 3.634598882 | -0.013109703 |
| C | -3.826493085 | 2.586266270 | 0.085546919 |
| C | -3.122060511 | 1.294669981 | 0.071049819 |
| C | -1.791413633 | 1.554770408 | -0.038219188 |
| C | -1.628101941 | 3.016031482 | -0.089537570 |
| C | -3.175549622 | 5.081345022 | -0.032198178 |
| H | -3.709460024 | 5.544997863 | -0.867641076 |
| H | -2.860956202 | 5.733611964 | 0.788520277 |
| H | -4.908014754 | 2.709856821 | 0.173825968 |
| H | -3.601938188 | 0.319198177 | 0.141584904 |
| H | -0.977716022 | 0.831983407 | -0.086025257 |
| H | -0.673314573 | 3.537348524 | -0.186390466 |

**Twisted MECI, BH&HLYP**

| Atom | $x$ | $y$ | $z$ |
|---|---|---|---|
| C | -2.889398757 | 3.626211039 | -0.012934663 |
| C | -3.821067061 | 2.587576122 | 0.066899276 |
| C | -3.121565969 | 1.309150675 | 0.061335474 |
| C | -1.797349245 | 1.568227726 | -0.028896909 |
| C | -1.633609295 | 3.015664411 | -0.070811688 |
| C | -3.172606619 | 5.067091224 | -0.032034187 |
| H | -3.810129753 | 5.504036170 | -0.794150776 |
| H | -2.751769390 | 5.732033603 | 0.715581424 |
| H | -4.895630883 | 2.711288206 | 0.137231721 |
| H | -3.595804939 | 0.339341587 | 0.127667785 |
| H | -0.991058547 | 0.848612956 | -0.072666401 |
| H | -0.685403729 | 3.534953173 | -0.149750909 |

**Twisted MECI, CAM-B3LYP**

| Atom | $x$ | $y$ | $z$ |
|---|---|---|---|
| C | -2.890088324 | 3.629762033 | -0.012986119 |
| C | -3.823336289 | 2.587760916 | 0.075546089 |
| C | -3.121549038 | 1.301865728 | 0.065894933 |
| C | -1.794595043 | 1.561366252 | -0.033283509 |
| C | -1.631533945 | 3.016451985 | -0.079485853 |
| C | -3.173950006 | 5.073932319 | -0.032110913 |
| H | -3.770538735 | 5.521867463 | -0.831212274 |
| H | -2.795333897 | 5.734477405 | 0.752415292 |
| H | -4.904604659 | 2.713334491 | 0.152559678 |
| H | -3.600259188 | 0.325876176 | 0.133270735 |
| H | -0.981827105 | 0.837676351 | -0.077967799 |
| H | -0.677774573 | 3.539817425 | -0.165169487 |

**Table S8 (continued).** Fulvene intersections (Table 6).

**Planar CI, M06-2X**

| Atom | $x$ | $y$ | $z$ |
|---|---:|---:|---:|
| C | -2.905937755 | 3.674546912 | -0.028918326 |
| C | -3.801206810 | 2.647046336 | -0.014499376 |
| C | -3.097525039 | 1.263385423 | -0.022571911 |
| C | -1.815671492 | 1.515477686 | -0.041520186 |
| C | -1.688282275 | 3.062552140 | -0.045674412 |
| C | -3.211979722 | 5.230409086 | -0.026993747 |
| H | -4.244425593 | 5.569081285 | -0.012291073 |
| H | -2.384878130 | 5.935102332 | -0.039929515 |
| H | -4.889676238 | 2.757975956 | 0.000984877 |
| H | -3.617322157 | 0.308217833 | -0.013572892 |
| H | -0.972901734 | 0.828264059 | -0.052688577 |
| H | -0.722841446 | 3.577355360 | -0.060503124 |

**Planar CI, PBE**

| Atom | $x$ | $y$ | $z$ |
|---|---:|---:|---:|
| C | -2.909410984 | 3.692299560 | -0.028618443 |
| C | -3.796441429 | 2.650891814 | -0.014636988 |
| C | -3.089869104 | 1.225983460 | -0.022644454 |
| C | -1.808356773 | 1.478060941 | -0.041523124 |
| C | -1.694019633 | 3.064431978 | -0.045463317 |
| C | -3.221259117 | 5.276839317 | -0.027558918 |
| H | -4.264829784 | 5.606782638 | -0.011344745 |
| H | -2.380574291 | 5.977722900 | -0.040244316 |
| H | -4.897309210 | 2.751809754 | 0.000852950 |
| H | -3.629588755 | 0.271109300 | -0.013360711 |
| H | -0.947263054 | 0.798694560 | -0.052957827 |
| H | -0.713347922 | 3.574727472 | -0.060750672 |

**Planar CI, TPSS**

| Atom | $x$ | $y$ | $z$ |
|---|---:|---:|---:|
| C | -2.906785878 | 3.678577685 | -0.028845950 |
| C | -3.805030250 | 2.644592685 | -0.014436249 |
| C | -3.096302337 | 1.244108963 | -0.022573173 |
| C | -1.809423817 | 1.497252579 | -0.041584268 |
| C | -1.683848688 | 3.061820018 | -0.045737577 |
| C | -3.218269667 | 5.261483294 | -0.027148112 |
| H | -4.258282022 | 5.595611041 | -0.011964257 |
| H | -2.382468716 | 5.964875527 | -0.040116476 |
| H | -4.898954751 | 2.746903081 | 0.001119369 |
| H | -3.624828055 | 0.288910830 | -0.013446778 |
| H | -0.958534292 | 0.813390017 | -0.052862561 |
| H | -0.710116139 | 3.570745060 | -0.060757770 |

**Twisted MECI, M06-2X**

| Atom | $x$ | $y$ | $z$ |
|---|---:|---:|---:|
| C | -2.889586681 | 3.627598373 | -0.013009197 |
| C | -3.822827799 | 2.587602526 | 0.095809136 |
| C | -3.122042760 | 1.301201456 | 0.074558740 |
| C | -1.793686599 | 1.560715249 | -0.041882593 |
| C | -1.631657004 | 3.015599545 | -0.099769505 |
| C | -3.174166984 | 5.075067798 | -0.032119156 |
| H | -3.664687494 | 5.543117293 | -0.888001922 |
| H | -2.901673430 | 5.715495630 | 0.809201888 |
| H | -4.901565440 | 2.716287613 | 0.185877861 |
| H | -3.597512212 | 0.325025280 | 0.142941680 |
| H | -0.983878524 | 0.835564776 | -0.087474050 |
| H | -0.681349808 | 3.540524168 | -0.198524806 |

**Twisted MECI, PBE**

| Atom | $x$ | $y$ | $z$ |
|---|---:|---:|---:|
| C | -2.892075558 | 3.639645767 | -0.013218016 |
| C | -3.828495422 | 2.584718164 | 0.108234541 |
| C | -3.124407185 | 1.289473143 | 0.081762490 |
| C | -1.786984327 | 1.550598523 | -0.048867930 |
| C | -1.625383850 | 3.014837946 | -0.112218960 |
| C | -3.176203892 | 5.084711084 | -0.032274705 |
| H | -3.584707352 | 5.577716069 | -0.930455984 |
| H | -2.989167739 | 5.718244754 | 0.851102907 |
| H | -4.916061257 | 2.711619765 | 0.215252632 |
| H | -3.608898017 | 0.307451471 | 0.154729930 |
| H | -0.966552583 | 0.823494938 | -0.099040542 |
| H | -0.666232325 | 3.541091414 | -0.227790920 |

**Twisted MECI, TPSS**

| Atom | $x$ | $y$ | $z$ |
|---|---:|---:|---:|
| C | -2.891607086 | 3.637743925 | -0.013160856 |
| C | -3.828044292 | 2.584298565 | 0.094338850 |
| C | -3.123222294 | 1.288390477 | 0.073480296 |
| C | -1.787712102 | 1.549343228 | -0.040548888 |
| C | -1.625610288 | 3.014588085 | -0.098301296 |
| C | -3.176864382 | 5.088331303 | -0.032249588 |
| H | -3.673944653 | 5.561773000 | -0.889287836 |
| H | -2.900331509 | 5.736206139 | 0.810086137 |
| H | -4.912178982 | 2.708057936 | 0.186897150 |
| H | -3.606112314 | 0.311437808 | 0.143972065 |
| H | -0.970749135 | 0.826241772 | -0.088286480 |
| H | -0.668454169 | 3.536948367 | -0.199419283 |

Table S9. Fulvene $S_0$ and $S_1$ minima (Table 7).

**$S_0$ minimum, B3LYP**

| Atom | $x$ | $y$ | $z$ |
|---|---:|---:|---:|
| C | -2.903758302 | 3.683697024 | -0.032681250 |
| C | -3.878969700 | 2.581323346 | -0.009605157 |
| C | -3.186656495 | 1.409594540 | 0.005994840 |
| C | -1.744558574 | 1.706692077 | -0.006174392 |
| C | -1.572021064 | 3.056592355 | -0.029039302 |
| C | -3.176773426 | 5.006603358 | -0.053338648 |
| H | -4.205624435 | 5.375837593 | -0.054408408 |
| H | -2.378310016 | 5.752969441 | -0.069893909 |
| H | -4.961264947 | 2.712499046 | -0.006191172 |
| H | -3.614726112 | 0.405995848 | 0.024615824 |
| H | -0.954515002 | 0.953972678 | 0.002090222 |
| H | -0.629637797 | 3.604626773 | -0.042553112 |

**$S_0$ minimum, BH&HLYP**

| Atom | $x$ | $y$ | $z$ |
|---|---:|---:|---:|
| C | -2.903907344 | 3.685108385 | -0.032894722 |
| C | -3.875601078 | 2.584851983 | -0.009733164 |
| C | -3.183589878 | 1.421775760 | 0.005832853 |
| C | -1.752272518 | 1.716605634 | -0.006417258 |
| C | -1.576294550 | 3.058416196 | -0.028906356 |
| C | -3.173591015 | 4.991378832 | -0.053322398 |
| H | -4.195119439 | 5.356349290 | -0.054041000 |
| H | -2.380326053 | 5.731059769 | -0.069549065 |
| H | -4.950098196 | 2.709603950 | -0.006069746 |
| H | -3.610186780 | 0.427014503 | 0.024287834 |
| H | -0.967096266 | 0.971448498 | 0.001745739 |
| H | -0.638420618 | 3.597277138 | -0.042151590 |

**$S_0$ minimum, CAM-B3LYP**

| Atom | $x$ | $y$ | $z$ |
|---|---:|---:|---:|
| C | -2.904038706 | 3.685503440 | -0.032747667 |
| C | -3.878013305 | 2.582588896 | -0.009633181 |
| C | -3.186030869 | 1.416560478 | 0.005895133 |
| C | -1.747901623 | 1.712770628 | -0.006312786 |
| C | -1.573271654 | 3.057282193 | -0.029004234 |
| C | -3.175030053 | 4.998622333 | -0.053199576 |
| H | -4.203511930 | 5.366008880 | -0.054272645 |
| H | -2.376252374 | 5.743193396 | -0.069771782 |
| H | -4.959479823 | 2.711636054 | -0.006177575 |
| H | -3.613340154 | 0.413482883 | 0.024497751 |
| H | -0.958783893 | 0.960220333 | 0.001999104 |
| H | -0.630836947 | 3.603011001 | -0.042491067 |

**$S_1$ minimum, B3LYP**

| Atom | $x$ | $y$ | $z$ |
|---|---:|---:|---:|
| C | -2.902236632 | 3.676174858 | -0.032663792 |
| C | -3.830549528 | 2.611360035 | -0.010410931 |
| C | -3.119646112 | 1.337354707 | 0.006897455 |
| C | -1.777582041 | 1.613855758 | -0.004412730 |
| C | -1.628407879 | 3.065025227 | -0.028951963 |
| C | -3.195144540 | 5.095934612 | -0.054661979 |
| H | -4.227494006 | 5.449858864 | -0.055396576 |
| H | -2.387283634 | 5.829496674 | -0.071124928 |
| H | -4.917105892 | 2.723305458 | -0.006663813 |
| H | -3.589651044 | 0.354559479 | 0.025351650 |
| H | -0.957234106 | 0.896830486 | 0.003126415 |
| H | -0.674548740 | 3.597150537 | -0.042284484 |

**$S_1$ minimum, BH&HLYP**

| Atom | $x$ | $y$ | $z$ |
|---|---:|---:|---:|
| C | -2.899714270 | 3.664327248 | -0.032441440 |
| C | -3.820689925 | 2.612481213 | -0.010487079 |
| C | -3.114569631 | 1.344974161 | 0.006718878 |
| C | -1.785226807 | 1.618793010 | -0.004443455 |
| C | -1.637786962 | 3.062117611 | -0.028874207 |
| C | -3.194382972 | 5.092455590 | -0.054640076 |
| H | -4.219129002 | 5.444722772 | -0.055363619 |
| H | -2.392943346 | 5.821574343 | -0.070986934 |
| H | -4.899611143 | 2.722731586 | -0.006718076 |
| H | -3.581988115 | 0.369556387 | 0.025064080 |
| H | -0.970203571 | 0.907496132 | 0.002977469 |
| H | -0.690274250 | 3.589655752 | -0.042025172 |

**$S_1$ minimum, CAM-B3LYP**

| Atom | $x$ | $y$ | $z$ |
|---|---:|---:|---:|
| C | -2.900673712 | 3.669006540 | -0.032521289 |
| C | -3.824857020 | 2.611679398 | -0.010446627 |
| C | -3.117241801 | 1.340498716 | 0.006807644 |
| C | -1.781003460 | 1.615732790 | -0.004425146 |
| C | -1.633631018 | 3.063022761 | -0.028903926 |
| C | -3.194427579 | 5.092657091 | -0.054660803 |
| H | -4.225967832 | 5.448137860 | -0.055396649 |
| H | -2.388043119 | 5.827439863 | -0.071108590 |
| H | -4.911192570 | 2.725644171 | -0.006683914 |
| H | -3.589879064 | 0.359140620 | 0.025272975 |
| H | -0.958838956 | 0.901037311 | 0.003004001 |
| H | -0.680764840 | 3.596888144 | -0.042157133 |

**Table S9 (continued).** Fulvene $S_0$ and $S_1$ minima (Table 7).

**$S_0$ minimum, M06-2X**

| Atom | $x$ | $y$ | $z$ |
|---|---:|---:|---:|
| C | -2.903340837 | 3.682181183 | -0.032700392 |
| C | -3.879400804 | 2.583049714 | -0.009688044 |
| C | -3.187361638 | 1.418644272 | 0.005823726 |
| C | -1.747532475 | 1.715216231 | -0.006296585 |
| C | -1.572158191 | 3.058262227 | -0.029080981 |
| C | -3.175132491 | 4.998897284 | -0.053358970 |
| H | -4.205556218 | 5.359992448 | -0.054101545 |
| H | -2.372136591 | 5.738548216 | -0.069718888 |
| H | -4.960093424 | 2.712037344 | -0.006099620 |
| H | -3.613951690 | 0.416966962 | 0.024481895 |
| H | -0.959631003 | 0.963663094 | 0.001858124 |
| H | -0.630285908 | 3.603495658 | -0.042347275 |

**$S_0$ minimum, PBE**

| Atom | $x$ | $y$ | $z$ |
|---|---:|---:|---:|
| C | -2.902770149 | 3.678772791 | -0.032604840 |
| C | -3.879189319 | 2.581651740 | -0.009604787 |
| C | -3.185952496 | 1.402592757 | 0.006110875 |
| C | -1.742432539 | 1.700036469 | -0.006070438 |
| C | -1.571926095 | 3.056915896 | -0.029047068 |
| C | -3.178634346 | 5.015611745 | -0.053470007 |
| H | -4.215236322 | 5.385832583 | -0.054522811 |
| H | -2.373441650 | 5.765951078 | -0.070138698 |
| H | -4.968648731 | 2.716508487 | -0.006219510 |
| H | -3.619141176 | 0.392526550 | 0.024860793 |
| H | -0.945136510 | 0.943347327 | 0.002215898 |
| H | -0.624420158 | 3.611206057 | -0.042688100 |

**$S_0$ minimum, TPSS**

| Atom | $x$ | $y$ | $z$ |
|---|---:|---:|---:|
| C | -2.903228930 | 3.681103696 | -0.032638708 |
| C | -3.879809164 | 2.580880522 | -0.009570495 |
| C | -3.186050046 | 1.403877485 | 0.006106640 |
| C | -1.742833189 | 1.701240104 | -0.006080620 |
| C | -1.571045523 | 3.056503784 | -0.029039340 |
| C | -3.178211888 | 5.013582335 | -0.053451665 |
| H | -4.208781968 | 5.384720983 | -0.054541209 |
| H | -2.378923035 | 5.762373285 | -0.070052127 |
| H | -4.964312059 | 2.714452795 | -0.006204260 |
| H | -3.615486903 | 0.398246521 | 0.024755261 |
| H | -0.950741167 | 0.947162184 | 0.002186636 |
| H | -0.627579984 | 3.607623771 | -0.042618366 |

**$S_1$ minimum, M06-2X**

| Atom | $x$ | $y$ | $z$ |
|---|---:|---:|---:|
| C | -2.902157719 | 3.676491778 | -0.032633680 |
| C | -3.827504232 | 2.613003093 | -0.010438908 |
| C | -3.119078560 | 1.341663252 | 0.006803639 |
| C | -1.779643328 | 1.617541881 | -0.004471187 |
| C | -1.631588667 | 3.065320521 | -0.028927515 |
| C | -3.192910381 | 5.085441635 | -0.054568241 |
| H | -4.223337895 | 5.440408501 | -0.055287876 |
| H | -2.387389597 | 5.819358900 | -0.070966019 |
| H | -4.913162025 | 2.727678959 | -0.006693850 |
| H | -3.591080698 | 0.361072674 | 0.025255606 |
| H | -0.958403689 | 0.903260412 | 0.002951205 |
| H | -0.679651296 | 3.599602358 | -0.042192954 |

**$S_1$ minimum, PBE**

| Atom | $x$ | $y$ | $z$ |
|---|---:|---:|---:|
| C | -2.903927031 | 3.684518688 | -0.032796511 |
| C | -3.836461125 | 2.610653327 | -0.010367114 |
| C | -3.123150462 | 1.333564384 | 0.006973811 |
| C | -1.772784213 | 1.611761156 | -0.004403272 |
| C | -1.622622202 | 3.066734441 | -0.029006300 |
| C | -3.195233341 | 5.096369340 | -0.054672327 |
| H | -4.234888536 | 5.452181672 | -0.055397773 |
| H | -2.381426212 | 5.834569483 | -0.071234904 |
| H | -4.930790238 | 2.724474456 | -0.006607932 |
| H | -3.595499787 | 0.343438021 | 0.025560618 |
| H | -0.947423703 | 0.888894528 | 0.003202736 |
| H | -0.662376664 | 3.603649454 | -0.042442566 |

**$S_1$ minimum, TPSS**

| Atom | $x$ | $y$ | $z$ |
|---|---:|---:|---:|
| C | -2.902911946 | 3.679680131 | -0.032716280 |
| C | -3.833368584 | 2.609698051 | -0.010363023 |
| C | -3.120582318 | 1.331503820 | 0.007001126 |
| C | -1.774154486 | 1.608901707 | -0.004341974 |
| C | -1.625000351 | 3.064722869 | -0.028961988 |
| C | -3.196424656 | 5.101985910 | -0.054730545 |
| H | -4.230462788 | 5.459303668 | -0.055528282 |
| H | -2.388363863 | 5.839327048 | -0.071256719 |
| H | -4.922204614 | 2.720473268 | -0.006603230 |
| H | -3.593138036 | 0.346895619 | 0.025495403 |
| H | -0.950800440 | 0.891176840 | 0.003212051 |
| H | -0.668648866 | 3.596738785 | -0.042344269 |

Table S10. Formaldehyde minima and singlet–triplet crossings (Table 8).

$CH_2O$**, B3LYP**

| Atom | $x$ | $y$ | $z$ |
|---|---:|---:|---:|
| C | 0.000000000 | -0.000000000 | 0.001119582 |
| O | -0.000000000 | 0.000000000 | 1.207394396 |
| H | 0.937782537 | -0.000000000 | -0.574255752 |
| H | -0.937782537 | 0.000000000 | -0.574255752 |

$CH_2O$**, BH&HLYP**

| Atom | $x$ | $y$ | $z$ |
|---|---:|---:|---:|
| C | 0.000000000 | 0.000000000 | 0.002491708 |
| O | -0.000000000 | -0.000000000 | 1.197114910 |
| H | 0.928872424 | 0.000000000 | -0.569802767 |
| H | -0.928872424 | -0.000000000 | -0.569802767 |

$CH_2O$**, CAM-B3LYP**

| Atom | $x$ | $y$ | $z$ |
|---|---:|---:|---:|
| C | 0.000000000 | -0.000000000 | 0.003014682 |
| O | 0.000000000 | -0.000000000 | 1.203423210 |
| H | 0.937065761 | 0.000000000 | -0.573218087 |
| H | -0.937065761 | 0.000000000 | -0.573218087 |

$CH_2O$**, PBE**

| Atom | $x$ | $y$ | $z$ |
|---|---:|---:|---:|
| C | -0.000000000 | -0.000000000 | -0.002266154 |
| O | -0.000000000 | -0.000000000 | 1.216815791 |
| H | 0.948939542 | -0.000000000 | -0.577270454 |
| H | -0.948939542 | 0.000000000 | -0.577270454 |

$CH_2O$**, PBE0**

| Atom | $x$ | $y$ | $z$ |
|---|---:|---:|---:|
| C | 0.000000000 | -0.000000000 | 0.002282379 |
| O | 0.000000000 | -0.000000000 | 1.205620059 |
| H | 0.939607278 | -0.000000000 | -0.573950123 |
| H | -0.939607278 | 0.000000000 | -0.573950123 |

$CH_2O$**, TPSS**

| Atom | $x$ | $y$ | $z$ |
|---|---:|---:|---:|
| C | 0.000000000 | 0.000000000 | -0.003098682 |
| O | 0.000000000 | 0.000000000 | 1.214762346 |
| H | 0.942644845 | -0.000000000 | -0.575821835 |
| H | -0.942644845 | 0.000000000 | -0.575821835 |

**HCOH,** $S_0/T_1$**, B3LYP**

| Atom | $x$ | $y$ | $z$ |
|---|---:|---:|---:|
| C | 0.000000000 | 0.000000000 | 0.000000000 |
| O | 0.000000000 | 0.000000000 | 1.333990460 |
| H | 0.921199350 | 0.000000000 | -0.584094479 |
| H | -0.354232090 | 0.825393408 | 1.695031553 |

**HCOH,** $S_0/T_1$**, BH&HLYP**

| Atom | $x$ | $y$ | $z$ |
|---|---:|---:|---:|
| C | 0.000000000 | 0.000000000 | 0.000000000 |
| O | 0.000000000 | 0.000000000 | 1.324216583 |
| H | 0.909528561 | 0.000000000 | -0.583931482 |
| H | -0.383205225 | 0.798539085 | 1.680713917 |

**HCOH,** $S_0/T_1$**, CAM-B3LYP**

| Atom | $x$ | $y$ | $z$ |
|---|---:|---:|---:|
| C | 0.000000000 | 0.000000000 | 0.000000000 |
| O | 0.000000000 | 0.000000000 | 1.328548941 |
| H | 0.917108966 | 0.000000000 | -0.587316989 |
| H | -0.374662822 | 0.813301244 | 1.689917152 |

**HCOH,** $S_0/T_1$**, PBE**

| Atom | $x$ | $y$ | $z$ |
|---|---:|---:|---:|
| C | 0.000000000 | 0.000000000 | 0.000000000 |
| O | 0.000000000 | 0.000000000 | 1.338702886 |
| H | 0.932823393 | 0.000000000 | -0.583879580 |
| H | -0.363199835 | 0.835356521 | 1.693893286 |

**HCOH,** $S_0/T_1$**, PBE0**

| Atom | $x$ | $y$ | $z$ |
|---|---:|---:|---:|
| C | 0.000000000 | 0.000000000 | 0.000000000 |
| O | 0.000000000 | 0.000000000 | 1.328071155 |
| H | 0.919067505 | 0.000000000 | -0.586802798 |
| H | -0.399141298 | 0.804930294 | 1.678018716 |

**HCOH,** $S_0/T_1$**, TPSS**

| Atom | $x$ | $y$ | $z$ |
|---|---:|---:|---:|
| C | 0.000000000 | 0.000000000 | 0.000000000 |
| O | 0.000000000 | 0.000000000 | 1.345470294 |
| H | 0.933003814 | 0.000000000 | -0.576000673 |
| H | -0.397746176 | 0.818152912 | 1.695304028 |

Table S11. $CH_2O^+$ minima and doublet–quartet crossings (Table 9).

$CH_2O^+$**, B3LYP**

| Atom | $x$ | $y$ | $z$ |
|---|---|---|---|
| C | 0.000000000 | 0.000000000 | 0.001051455 |
| O | -0.000000000 | -0.000000000 | 1.187596834 |
| H | 0.966941550 | 0.000000000 | -0.564323238 |
| H | -0.966941550 | -0.000000000 | -0.564323238 |

$CH_2O^+$**, BH&HLYP**

| Atom | $x$ | $y$ | $z$ |
|---|---|---|---|
| C | -0.000000000 | 0.000000000 | -0.011157794 |
| O | 0.000000000 | 0.000000000 | 1.173579085 |
| H | 0.963376660 | -0.000000000 | -0.551210024 |
| H | -0.963376660 | 0.000000000 | -0.551210024 |

$CH_2O^+$**, CAM-B3LYP**

| Atom | $x$ | $y$ | $z$ |
|---|---|---|---|
| C | -0.000000000 | -0.000000000 | -0.000047794 |
| O | -0.000000000 | -0.000000000 | 1.182219738 |
| H | 0.968703507 | -0.000000000 | -0.561085192 |
| H | -0.968703507 | 0.000000000 | -0.561085192 |

$CH_2O^+$**, PBE**

| Atom | $x$ | $y$ | $z$ |
|---|---|---|---|
| C | -0.000000000 | -0.000000000 | 0.010804370 |
| O | 0.000000000 | 0.000000000 | 1.200743023 |
| H | 0.970925115 | -0.000000000 | -0.575772045 |
| H | -0.970925115 | -0.000000000 | -0.575772045 |

$CH_2O^+$**, PBE0**

| Atom | $x$ | $y$ | $z$ |
|---|---|---|---|
| C | 0.000000000 | -0.000000000 | -0.000020232 |
| O | -0.000000000 | 0.000000000 | 1.184145866 |
| H | 0.969087955 | 0.000000000 | -0.562059917 |
| H | -0.969087955 | -0.000000000 | -0.562059917 |

$CH_2O^+$**, TPSS**

| Atom | $x$ | $y$ | $z$ |
|---|---|---|---|
| C | -0.000000000 | -0.000000000 | 0.002184938 |
| O | -0.000000000 | 0.000000000 | 1.195901113 |
| H | 0.969070675 | 0.000000000 | -0.569045982 |
| H | -0.969070675 | -0.000000000 | -0.569045982 |

$CH_2O^+$**, D/Q, B3LYP**

| Atom | $x$ | $y$ | $z$ |
|---|---|---|---|
| C | 0.000000000 | 0.000000000 | 0.000000000 |
| O | 0.000000000 | 0.000000000 | 1.925387898 |
| H | 1.083085797 | 0.000000000 | -0.091972320 |
| H | -0.550270299 | 0.932887632 | -0.091962495 |

$CH_2O^+$**, D/Q, BH&HLYP**

| Atom | $x$ | $y$ | $z$ |
|---|---|---|---|
| C | 0.000000000 | 0.000000000 | 0.000000000 |
| O | 0.000000000 | 0.000000000 | 1.827120560 |
| H | 1.082067123 | 0.000000000 | -0.005002967 |
| H | -0.319811677 | 1.033727104 | -0.004981973 |

$CH_2O^+$**, D/Q, CAM-B3LYP**

| Atom | $x$ | $y$ | $z$ |
|---|---|---|---|
| C | 0.000000000 | 0.000000000 | 0.000000000 |
| O | 0.000000000 | 0.000000000 | 1.881336505 |
| H | 1.085609911 | 0.000000000 | -0.051544952 |
| H | -0.446993530 | 0.989315803 | -0.051542746 |

$CH_2O^+$**, D/Q, PBE**

| Atom | $x$ | $y$ | $z$ |
|---|---|---|---|
| C | 0.000000000 | 0.000000000 | 0.000000000 |
| O | 0.000000000 | 0.000000000 | 2.037859328 |
| H | 1.083474807 | 0.000000000 | -0.160434445 |
| H | -0.693587271 | 0.832379445 | -0.160428451 |

$CH_2O^+$**, D/Q, PBE0**

| Atom | $x$ | $y$ | $z$ |
|---|---|---|---|
| C | 0.000000000 | 0.000000000 | 0.000000000 |
| O | 0.000000000 | 0.000000000 | 1.883179262 |
| H | 1.085584716 | 0.000000000 | -0.084713142 |
| H | -0.499299864 | 0.963938029 | -0.084782792 |

$CH_2O^+$**, D/Q, TPSS**

| Atom | $x$ | $y$ | $z$ |
|---|---|---|---|
| C | 0.000000000 | 0.000000000 | 0.000000000 |
| O | 0.000000000 | 0.000000000 | 1.979447491 |
| H | 1.083140234 | 0.000000000 | -0.125590201 |
| H | -0.661893583 | 0.857383155 | -0.125478318 |


\end{document}